\documentclass[twocolumn,prb,superscriptaddress,amsmath,amssymb]{revtex4-2}
\usepackage{graphicx,color,dsfont}
\usepackage{mathtools,amsbsy}
\usepackage[T1]{fontenc}
\usepackage[colorlinks=true, urlcolor=blue, citecolor=blue, linkcolor=blue]{hyperref}

\def\nn{\nonumber}
\newcommand{\up}{\uparrow}
\newcommand{\dn}{\downarrow}
\begin{document}


\title{Quantum-geometric fingerprint of superconducting Lifshitz transition}

\author{A. Sinner}
\email{andreas.sinner@uni.opole.pl}
\author{V.A. Stephanovich}
\affiliation{Institute of Physics, University of Opole, Oleska 48, 45-052 Opole, Poland}
\author{M. Lewenstein}
\affiliation{ICFO – Institut de Ciencies Fotoniques, The Barcelona Institute of Science and Technology, 08860 Castelldefels (Barcelona), Spain}

\begin{abstract}
On a checkerboard lattice, a Haldane-type gap turns the lower band into a nearly flat Chern one. Tuning the filling drives a normal-state Lifshitz transition, at which a zero-energy ring around the $M$ point shrinks to a point. Uniform on-site singlet pairing appears as chiral $d+id$ within this band, but at the band edge it couples the band only to the upper one. Therefore we solve the Bogoliubov--de Gennes problem for both bands. Its exact solution at the $M$ point defines a superconducting Lifshitz mass, which combines the filling, the Haldane gap, and the pairing amplitude, and reduces to the normal-state Lifshitz mass without pairing. The chiral phase whose Chern number equals two occupies a half-disk in the plane of filling and pairing amplitude and is separated from the normal-state Lifshitz point by a window in which the normal state has a Fermi ring while the superconducting state exhibits singular quantum geometry. At the transition, the quantum geometry of the lowest pair-breaking transition, which we call the {\em{Bogoliubov pair}}, develops a singular contour, on which the metric bubbles degenerate into line segments, while the spin Hall response jumps between quantized plateaus. These results establish the superconducting Lifshitz transition as the common origin of the topological, geometric, and spectroscopic signatures of the paired state.
\end{abstract}

\maketitle

\section{Introduction}

\begin{figure*}[t]
\includegraphics[width=15.0cm]{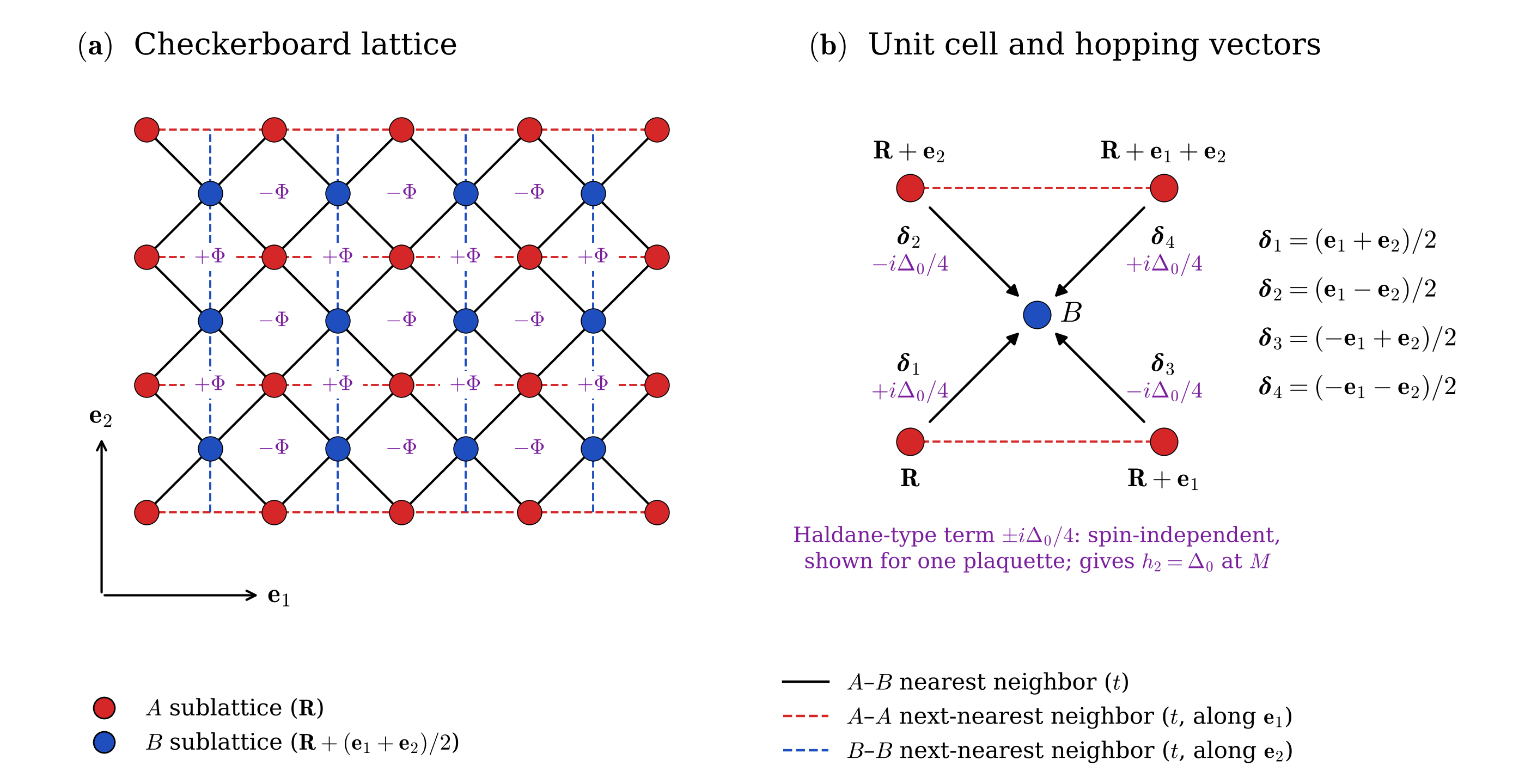}
\caption{
(a) Checkerboard lattice: $A$ sites (red) at $\mathbf R$, $B$ sites (blue) at $\mathbf R+(\mathbf e_1+\mathbf e_2)/2$; nearest-neighbor $A$--$B$ bonds (solid) and
next-nearest-neighbor $A$--$A$ ($B$--$B$) bonds along $\mathbf e_1$ ($\mathbf e_2$) (dashed). Neighboring plaquettes carry fluxes $\pm\Phi$ defined in Eq.~(\ref{eq:StagFlux}), 
so that the net flux per unit cell vanishes. (b) Unit cell with the nearest-neighbor vectors $\boldsymbol\delta_{1,\dots,4}$. The staggered imaginary amplitudes $\pm i\Delta_0/4$ represent the Haldane-type, time-reversal-breaking mass,
identical for both spin projections.
}
\label{fig:Lattice}
\end{figure*}

Two-dimensional bands with a quadratic dispersion are a sensitive setting in which band topology, interactions, and superconductivity become intertwined. Unlike the linear spectrum of a Dirac cone, a quadratic spectrum has a finite density of states, so that weak perturbations such as spin--orbit coupling, strain, and electronic interactions qualitatively reshape it~\cite{Sun2009QBCP}. Checkerboard-type electronic structures have recently been realized experimentally~\cite{Hu2023}. A gap at the $M$ point separates the two quadratically dispersing bands and creates a band edge (i.e. global spectral minimum) in the lower band. With the Fermi level slightly above this edge, the Fermi surface is a closed ring around $M$. Upon tuning the filling, this ring contracts to a point and disappears, producing a Lifshitz transition between a nodal-ring and a fully gapped regime~\cite{Lifshitz1960,Blanter1994,Volovik2017}.

Lifshitz transitions are conventionally identified through their spectral and thermodynamic consequences: the reconstruction of the Fermi surface produces characteristic anomalies in the density of states, specific heat, compressibility, and ordering susceptibilities~\cite{Stephanovich2017}. A closely related normal-state checkerboard construction was studied in Ref.~\cite{Sinner2026b}, where these thermodynamic signatures were contrasted with an unexpectedly weak response of the clean-limit longitudinal conductivity. In Ref.~\cite{Sinner2026} a related model was used to explore superconductivity in a multiband system with flat and dispersive bands. In those particle-hole-symmetric four-band systems, however, the two conjugate sectors carry opposite topological charges, so that the Lifshitz transition is topologically trivial as a whole.

The nature of the gap at $M$ point is decisive. Haldane showed that a staggered magnetic flux with zero net value---equivalently, a time-reversal-breaking mass of opposite sign in the two valleys---turns a Dirac semimetal into a Chern insulator with a quantized Hall response in the absence of Landau levels~\cite{Haldane1988}. Kane and Mele recognized that two time-reversed copies of this construction, with masses of opposite sign for the two spin projections, produce instead a time-reversal-invariant quantum spin Hall state characterized by a $\mathbb{Z}_2$ invariant~\cite{KaneMele2005a,KaneMele2005b}. Which scenario is realized is decided by the relative sign of the mass terms in the spin and valley sectors~\cite{Hill2011}. The checkerboard model studied here inherits this dichotomy: a gap of the same sign for both spin projections acts as a Haldane-type mass, breaks time-reversal symmetry, and turns the lower band into a nearly flat Chern band~\cite{Sun2011,Neupert2011,Sheng2011}.

Here we ask what becomes of the Lifshitz transition when this Chern band develops superconducting order. We consider the simplest pairing, a uniform on-site singlet amplitude $\Delta^{}_{SC}$, and solve the Bogoliubov--de Gennes (BdG) problem without any projecting onto the low-energy states. Projection is the customary route for flat-band superconductors~\cite{Peotta2015,Julku2016}, and here it yields an intraband gap function with chiral $d+id$ symmetry, suggesting a topological transition exactly at the normal-state Lifshitz point. This picture fails at the band edge. There the two band states are chiral orbitals of opposite angular momentum, the intraband form factor vanishes, and the on-site pairing acts purely between the bands.

Our main results are the following. (i)~At the $M$ point the BdG Hamiltonian decouples exactly, which identifies the superconducting Lifshitz mass 
$$\lambda^{}_{SC}=\sqrt{k_\xi^4+\Delta_{SC}^2}-|\Delta^{}_0|.$$ Here $|\Delta^{}_0|$ is the Haldane-type gap at the $M$ point, and $k^2_\xi$ is the energy of the flat part of the lower band measured from the Fermi level (in units of $t/2$, with $t$ the hopping amplitude), which fixes the filling. The Bogoliubov levels closest to zero energy at $M$ lie at $\pm\lambda^{}_{SC}$. For $\Delta^{}_{SC}\to0$ and $k^2_\xi>0$, $\lambda^{}_{SC}$ reduces to the normal-state Lifshitz mass $\lambda=k^2_\xi-|\Delta^{}_0|$, whose sign distinguishes the ring phase ($\lambda<0$) from the gapped phase ($\lambda>0$). A closed form of the continuum spectrum shows that the gap closes only at $M$, and lattice Chern numbers ${\cal C}$ of the occupied BdG bands confirm the resulting phase diagram: $|{\cal C}|=2$ in the half-disk $k_\xi^4+\Delta_{SC}^2<\Delta_0^2$, i.e., for $\lambda^{}_{SC}<0$, and $C=0$ outside. We will call the phase within this half-disk the {\it Chern phase}. 
The topological transition is thus shifted away from the normal-state Lifshitz point into the ring phase. The Chern phase is adiabatically connected to the paired Chern insulator of the filled band. (ii)~L\"owdin partitioning around $M$ yields an effective chiral $d+id$ theory with mass $\lambda^{}_{SC}$, which reproduces the quasiparticle gap quantitatively. (iii)~We call the two Bogoliubov states closest to zero energy, $|\pm\rangle$ at $\pm E^{}_{dd}$, the {\em {Bogoliubov pair}}. The transition between them is the lowest-energy pair-breaking excitation. The band-resolved quantum geometric tensor of this transition has rank one. Its real part, the quantum metric $g$, and its imaginary part, the Berry curvature $\Omega^{}_{12}$, therefore obey $\det g=\Omega^2_{12}$ for any number of bands. Its singular contour nucleates at $M$ exactly at the topological transition, and we give it in closed form. 
The contour exists only for $\lambda^{}_{SC}>0$ with ${\cal C}=0$.  We will call this phase the {\it singular-quantum-metric phase}, or {\it singular-metric phase} for short. (iv)~The static spin Hall conductivity switches between quantized plateaus at the same point, and a sub-gap resonance at twice the quasiparticle gap marks the Chern phase.

The paper is organized as follows. Section~\ref{sec:qbcp} introduces the lattice model and its low-energy limit. Section~\ref{sec:SC} introduces the pairing, solves the $M$ point exactly, and establishes the phase diagram. Section~\ref{sec:eff} derives the effective theory near $M$. Section~\ref{sec:geom} analyzes the quantum geometry of the Bogoliubov pair, Sec.~\ref{sec:volume} the quantum volume enclosed by its singular contour, and Sec.~\ref{sec:EMR} the dynamical spin response. Section~\ref{sec:proj} explains why the band-projected theory fails, and Sec.~\ref{sec:concl} concludes. The appendices contain benchmark Berry-flux calculations, the matrix elements of the Kubo formula, the L\"owdin matrix elements, the exact quantum geometry of the Bogoliubov pair, and the numerical methods.
\section{Tight-binding model of the checkerboard lattice and low-energy approximation}
\label{sec:qbcp}

The lattice model is the checkerboard-lattice quadratic chiral band (QCB) model of Sun {\it et al.}~\cite{Sun2009QBCP}, augmented by a Haldane-type gap $\Delta^{}_{0}$~\cite{Haldane1988,Sun2011,Neupert2011,Sheng2011}; the lattice is sketched in Fig.~\ref{fig:Lattice}. The tight-binding Hamiltonian reads
\begin{equation}
{\cal H}^{}_{\rm QCB} = {\cal H}^{}_{\rm NNN} + {\cal H}^{}_{\rm NN} + {\cal H}^{}_{\rm CP} + {\cal H}^{}_{\rm H} .
\end{equation}
The individual terms are the hopping between same-sublattice sites,
\begin{equation}
{\cal H}^{}_{\rm NNN} = t\sum_{\mathbf R} \left( a_{\mathbf R}^{\dagger}a_{\mathbf R+\mathbf e_1} + b_{\mathbf R}^{\dagger}b_{\mathbf R+\mathbf e_2} +\mathrm{h.c.} \right) ;
\end{equation}
the nearest-neighbor hopping along the diagonals of the square plaquettes,
\begin{equation}
\label{eq:TBdiag}
{\cal H}^{}_{\rm NN} = t\sum_{\mathbf R}\sum_{j=1}^{4} \left( a_{\mathbf R}^{\dagger}b_{\mathbf R+\boldsymbol\delta_j} +\mathrm{h.c.} \right) ;
\end{equation}
the on-site term that sets the chemical potential,
\begin{equation}
{\cal H}^{}_{\rm CP} = -\epsilon^{}_0\sum_{\mathbf R} \left( a_{\mathbf R}^{\dagger}a_{\mathbf R} +b_{\mathbf R}^{\dagger}b_{\mathbf R} \right) ;
\end{equation}
and the Haldane-type gap,
\begin{equation}
\label{eq:TH}
\mathcal H^{}_{\rm H} = \frac{\Delta^{}_0}{4}\sum_{\mathbf R}\sum_{j=1}^{4} \left(a^\dagger_{\mathbf R} e^{i\varphi^{}_{j}} b_{\mathbf R+\boldsymbol\delta_j} + {\rm h.c.}\right) .
\end{equation}
Here $\mathbf{R}=n_1\mathbf{e}_1+n_2\mathbf{e}_2$ labels the unit cells, with primitive vectors $\mathbf{e}_1=(1,0)$ and $\mathbf{e}_2=(0,1)$ (lattice constant set to unity); $a_{\mathbf R}$ and $b_{\mathbf R}$ annihilate fermions on the two sublattice sites of the unit cell at $\mathbf R$; and
\begin{equation}
(\boldsymbol{\delta}_{1} , \boldsymbol{\delta}_{2} , \boldsymbol{\delta}_{3} ,\boldsymbol{\delta}_{4} ) = \frac{1}{2}\left( \mathbf e_1+\mathbf e_2, \mathbf e_1-\mathbf e_2, -\mathbf e_1+\mathbf e_2, -\mathbf e_1-\mathbf e_2 \right)
\end{equation}
are the four displacements connecting the two sublattices. The alternating sign of the Haldane-type amplitude on these bonds is encoded in the phases $\varphi^{}_{j} = s_j\pi/2$ with $(s_1,s_2,s_3,s_4)=(+,-,-,+)$, i.e., in imaginary amplitudes $\pm i\Delta^{}_0/4$. Combined with ${\cal H}^{}_{\rm NN}$, these complex hoppings generate staggered fluxes of opposite sign through neighboring elementary plaquettes, cf. Fig.~\ref{fig:Lattice},
\begin{equation}
\label{eq:StagFlux}
\Phi= 4 \arctan\left(\frac{\Delta^{}_0}{4t}\right),
\end{equation}
with zero net flux per unit cell.

\begin{figure*}[t]
\includegraphics[width=15.0cm]{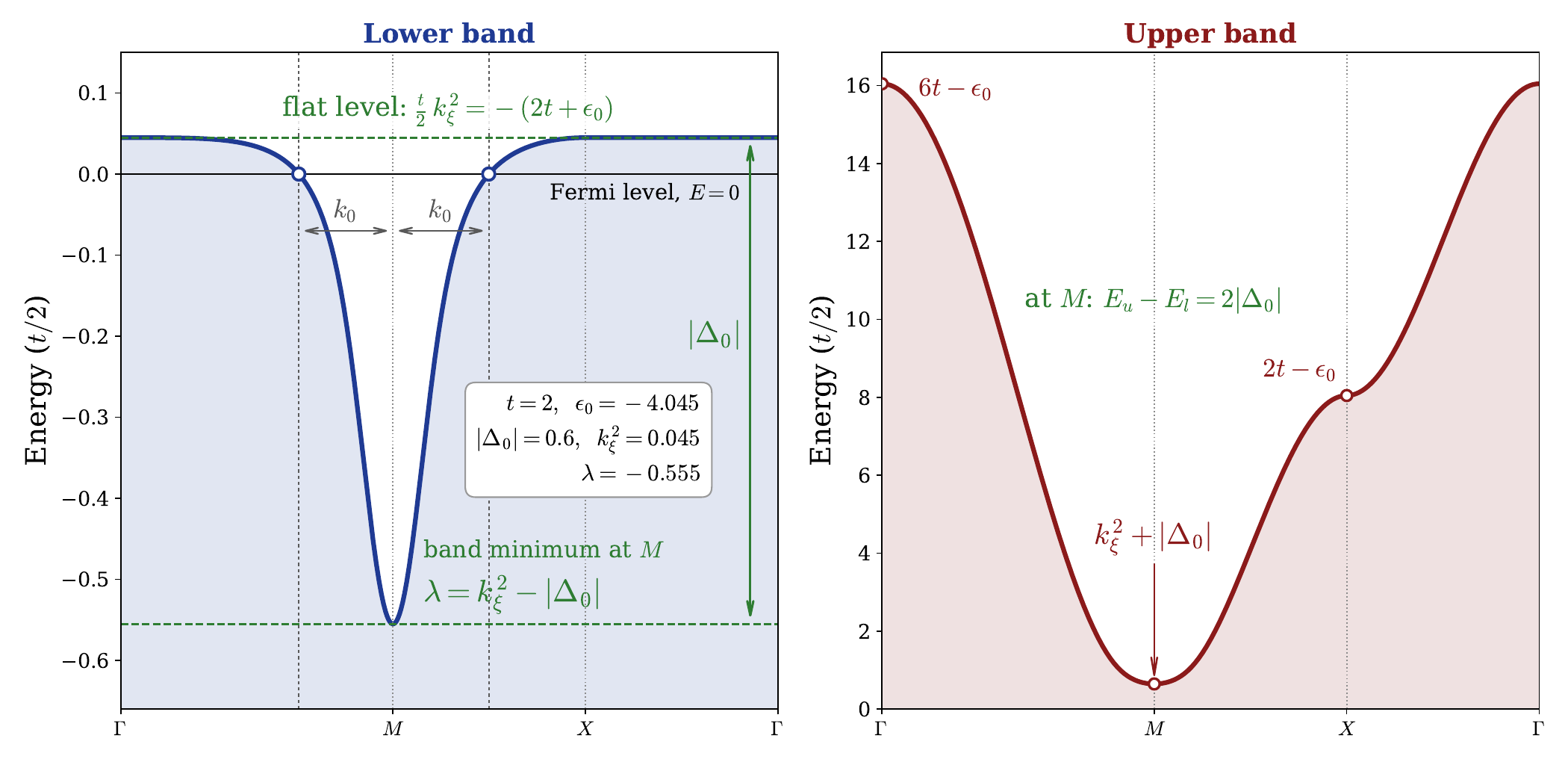}
\caption{
	Lower (left) and upper (right) band of the lattice Hamiltonian~(\ref{eq:HQBC}) along $\Gamma$--$M$--$X$--$\Gamma$, for $t=2$, $\epsilon^{}_0=-4.045$, and $|\Delta^{}_0|=0.6$; energies in units of $t/2$. The on-site energy $\epsilon^{}_0$ (the chemical potential) fixes the flat level of the lower band, $(t/2)k^2_\xi=-(2t+\epsilon^{}_0)$, Eq.~(\ref{eq:kxi}). Here $k^2_\xi=0.045$, slightly above the Fermi level $E=0$. The Haldane-type gap pulls the band down by $|\Delta^{}_0|$ at $M$, to its minimum $\lambda=k^2_\xi-|\Delta^{}_0|=-0.555$, the normal-state Lifshitz mass; $\lambda<0$ places the panel in the ring phase. Open circles: zero-energy (Fermi) ring, of radius $k^{}_0=1.53$ along $\Gamma$--$M$ and $1.57$ along $M$--$X$, measured from $M$. This is far from the Lifshitz point, so Eq.~(\ref{eq:ring}), which gives $k^{}_0=2.0$, is not quantitative here. In the upper band the labels give the exact values $6t-\epsilon^{}_0$ at $\Gamma$, $2t-\epsilon^{}_0$ at $X$, and $k^2_\xi+|\Delta^{}_0|$ at $M$, where the two bands are split by $2|\Delta^{}_0|$. Note the different energy scales of the two panels.
}
\label{fig:Bands}
\end{figure*}

The Fourier transforms of the nearest-neighbor and Haldane-type vertices are
\begin{eqnarray}
\sum_{j=1}^{4} e^{i\mathbf{k}\cdot\boldsymbol{\delta}_j} &=& 4\cos\left(\frac{k_1}{2}\right) \cos\left(\frac{k_2}{2}\right), \\
\sum_{j=1}^{4} s_j e^{i\mathbf{k}\cdot\boldsymbol{\delta}_j} &=& -4\sin\left(\frac{k_1}{2}\right) \sin\left(\frac{k_2}{2}\right).
\end{eqnarray}
In the sublattice representation, 
\begin{equation}
{\cal H}^{}_{\rm QCB} = \sum_{\bf k} A^{\dag}_{\bf k} \cdot H^{}_{\rm QCB}({\bf k}) A^{}_{\bf k}
\end{equation}
with spinors $A^{}_{\bf k} = (a^{}_{\bf k},b^{}_{\bf k})^{\rm T}$ and
\begin{equation}
\label{eq:HQBC}
H^{}_{\rm QCB} = \left[
\begin{array}{cc}
h^{}_0 + h^{}_3 & h^{}_1 - i h^{}_2 \\
h^{}_1 + i h^{}_2 & h^{}_0 - h^{}_3
\end{array}
\right] ,
\end{equation}
where
\begin{eqnarray}
\label{eq:HQBCpauliA}
h^{}_0 &=& t(\cos k^{}_1 + \cos k^{}_2) - \epsilon^{}_0, \\
\label{eq:HQBCpauliB}
h^{}_1 &=& 4t\cos(k^{}_1/2)\cos(k^{}_2/2), \\
\label{eq:HQBCpauliC}
h^{}_2 &=& \Delta^{}_0\sin(k^{}_1/2)\sin(k^{}_2/2), \\
\label{eq:HQBCpauliD}
h^{}_3 &=& t(\cos k^{}_1 - \cos k^{}_2).
\end{eqnarray}
In the Pauli basis,
\begin{equation}
\label{eq:yi1}
H^{}_{\rm QCB} = h^{}_0\sigma^{}_0 + h^{}_1\sigma^{}_1 + h^{}_2\sigma^{}_2 + h^{}_3\sigma^{}_3 ,
\end{equation}
with $\sigma^{}_0$ representing the 2$\times$2 unity matrix. 
All four coefficients $h^{}_i$ are energies, while ${\bf k} =(k^{}_1,k^{}_2)$ are dimensionless lattice momenta.

Time reversal acts as $H^{}_{\rm QCB} ({\bf k})\rightarrow H^{\ast}_{\rm QCB}(-{\bf k})$. Since $h_{0,1,2,3}(-{\bf k})=h_{0,1,2,3}({\bf k})$, $\sigma_{1,3}$ are real and $\sigma_2^*=-\sigma_2$, the term $h_2\sigma_2$ changes sign, equivalently $\Delta^{}_0\rightarrow-\Delta^{}_0$, and so does the Berry curvature. The complex hopping pattern therefore breaks time-reversal symmetry in a gauge-invariant manner. We choose the same $\Delta^{}_0$ for both spin projections. Since time reversal maps the spin-$\up$ sector with $+\Delta^{}_0$ onto a spin-$\dn$ sector with $-\Delta^{}_0$, it is not a symmetry of the model, and the gap is of Haldane type. The opposite signs of $\Delta^{}_0$ in the two spin sectors would instead produce the time-reversal-invariant Kane--Mele construction.

The lower ($l$) and upper ($u$) bands are
\begin{equation}
\label{eq:TBbands}
E^{}_{l,u} = h^{}_0 \mp E^{}_k, \  E^{}_k = \sqrt{h^2_1 + h^2_2 + h^2_3} .
\end{equation}
Since $h^2_1+h^2_3 = t^2(\cos k_1+\cos k_2+2)^2$, the lower band is exactly flat for $\Delta^{}_0=0$, $E^{}_l=-(2t+\epsilon^{}_0)$. 
The Haldane-type gap bends it primarily in the vicinity of the $M$ point, where $h^{}_1=h^{}_3=0$.

Figure~\ref{fig:Bands} shows the two bands in the regime with a zero-energy contour. Near the $M$ point, $k^{}_i\to\pi+k^{}_i$, the Hamiltonian becomes
\begin{eqnarray}
\nn
H^{}_{\rm QCB} &\approx& -(2t+\epsilon^{}_0)\sigma^{}_0 + \frac{t}{2} k^2 \sigma^{}_0 \\
\label{eq:SimplHam}
&&+ \frac{t}{2}(k^2_1 - k^2_2) \sigma^{}_3 + tk^{}_1k^{}_2 \sigma^{}_1 + \Delta^{}_{0}\sigma^{}_2 ,
\end{eqnarray}
where $k=(k^{2}_1+k^{2}_2)^{1/2}$ is now the dimensionless momentum measured from $M$. This follows from Eqs.~(\ref{eq:HQBCpauliA})--(\ref{eq:HQBCpauliD}) with $\cos(\pi+k^{}_i) \simeq -1 + k^2_i/2$ in $h^{}_0$ and $h^{}_3$ and $\cos[(\pi+k^{}_i)/2]\simeq -k^{}_i/2$ in $h^{}_1$. Formally $h^{}_2\simeq\Delta^{}_0(1-k^2/8)$, but this correction is of the same order, $O(\Delta_0^2/t)$, as the neglected $k^4$ terms in $h^{}_{0,1,3}$, so that $h^{}_2=\Delta^{}_0$ may be kept consistently.
With $h^2_1 + h^2_3 \simeq t^2 k^4/4$ the bands become
\begin{equation}
\label{eq:Epm_dim}
E^{}_{u,l} = -(2t+\epsilon^{}_0) + \frac{t}{2} k^2 \pm \frac{t}{2}\sqrt{k^4 + \tilde\Delta^{2}_{0}} ,
\end{equation}
with the dimensionless Haldane-type gap $\tilde\Delta^{}_{0} = 2\Delta^{}_{0}/t$.
We define
\begin{equation}
\label{eq:kxi}
\frac{t}{2}k^2_\xi \equiv -(2t+\epsilon^{}_0) ,
\end{equation}
the energy of the flat part of the lower band relative to the Fermi level; $k^2_\xi$ is a parameter and may have either sign. The lower band,
\begin{equation}
E^{}_l = \frac{t}{2}\left(k^2 + k^2_\xi - \sqrt{k^4 + \tilde\Delta^{2}_{0}}\right) ,
\end{equation}
for $k^2_\xi>0$ crosses zero energy on a ring of radius $k^{}_0$,
\begin{equation}
\label{eq:ring}
k^2_{0} + k^2_\xi = \sqrt{k^4_0 + \tilde\Delta^{2}_{0}} , \ {\rm i.e.,} \ k^2_0 = \frac{\tilde\Delta^{2}_{0} - k^4_\xi }{2 k^2_\xi} .
\end{equation}
The ring exists for $0<k^2_\xi<|\tilde\Delta^{}_{0}|$. For $k^2_\xi>|\tilde\Delta^{}_{0}|$ the lower band is empty and at $k^2_\xi=|\tilde\Delta^{}_{0}|$ the ring shrinks to the $M$ point. This is the normal-state Lifshitz point. Far from $M$ the band flattens, and for $k^2_\xi<0$ it is completely filled. The normal state is then a Chern insulator, since the lower band carries Chern number $-1$ per spin (we computed it on the lattice with the method of Ref.~\cite{Fukui2005}). From now on we set $t=2$, so that $\tilde\Delta^{}_{0}=\Delta^{}_{0}$ and all energies are measured in units of $t/2$. The quantity
\begin{equation}
\label{eq:LifPar}
\lambda=k^2_\xi - |\Delta^{}_0|
\end{equation}
will be called the normal-state Lifshitz mass. Importantly, near $\lambda=0$, $k^2_0\simeq|\lambda|$.

\section{Superconductivity with on-site singlet pairing}
\label{sec:SC}

\subsection{Bogoliubov--de Gennes Hamiltonian}

By tuning $\epsilon^{}_0$, the lower band can be brought to the Fermi level while it remains separated from the upper band. We assume an effective attraction that produces a uniform on-site singlet amplitude $\Delta^{}_{SC}$ on both sublattices, and we do not address its microscopic origin. 
In the lattice Nambu basis $\Psi^{}_{\bf k}=(a^{}_{{\bf k}\up},b^{}_{{\bf k}\up},a^\dagger_{-{\bf k}\dn},b^\dagger_{-{\bf k}\dn})^{\rm T}$,
\begin{equation}
\label{eq:BdG}
H^{}_{\rm BdG}({\bf k}) = \left(
\begin{array}{cc}
H^{}_{\rm QCB}({\bf k}) &  \Delta^{}_{SC}\sigma^{}_0   \\
 \Delta^{}_{SC}\sigma^{}_0  & -H^\ast_{\rm QCB}(-{\bf k})
\end{array}
\right) ,
\end{equation}
where $H^{}_{\rm QCB}$ is the lattice Hamiltonian~(\ref{eq:HQBC}) or its asymptotic form~(\ref{eq:SimplHam}). 
Without loss of generality, the gap parameter $\Delta^{}_{SC}$ is assumed to be real. 
Since the Haldane-type mass is the same for both spins, the hole block is $-H^{}_{\rm QCB}$ with $\Delta^{}_0\to-\Delta^{}_0$ in the $\sigma^{}_2$ term; for the asymptotic model it reads 
\begin{eqnarray}
\nn
-H^\ast_{\rm QCB}(-{\bf k}) &=& -(k^2+k^2_\xi)\sigma^{}_0-2k^{}_1k^{}_2\sigma^{}_1 \\
&&+\Delta^{}_0\sigma^{}_2-(k^2_1-k^2_2)\sigma^{}_3.
\end{eqnarray}
Under a spin rotation about the $z$ axis, perpendicular to the lattice plane, all components of $\Psi^{}_{\bf k}$ acquire the same phase. Hence the spin current is 
\begin{equation}
\label{eq:SpinCurrent}
j^{}_\mu=\partial^{}_{k^{}_\mu}H^{}_{\rm BdG},
\end{equation}
a property we use in Sec.~\ref{sec:EMR}~\cite{Senthil1999}. A rotation of ${\bf k}$ by an angle $\alpha$ is implemented by the real orthogonal matrix $e^{-i\alpha\sigma^{}_2}$ acting on both Nambu blocks, which leaves the pairing term invariant. The asymptotic BdG problem is therefore isotropic.

\subsection{Band projection and interband pairing}

In the band basis, 
\begin{equation}
H^{}_{\rm QCB} = E^{}_l |l\rangle\langle l| + E^{}_u|u\rangle\langle u|,
\end{equation}
with eigenstates
\begin{equation}
| l \rangle = \frac{1}{\sqrt{N^{}_l}} \left(
\begin{array}{c}
- h^{}_1 + ih^{}_2 \\
h^{}_3 + E^{}_k
\end{array}
\right), \;
| u \rangle = \frac{1}{\sqrt{N^{}_u}} \left(
\begin{array}{c}
- h^{}_1 + ih^{}_2 \\
h^{}_3 - E^{}_k
\end{array}
\right)
\end{equation}
and $N^{}_{l,u} = 2E^{}_k(E^{}_k \pm h^{}_3)$ with $E^{}_k$ defined in Eq.~(\ref{eq:TBbands}). 
All $h^{}_i$ are even in ${\bf k}$, so $|n,-{\bf k}\rangle=|n,{\bf k}\rangle$. The hole partner of $|n,{\bf k}\rangle$ in Eq.~(\ref{eq:BdG}) is ${\cal K}|n,-{\bf k}\rangle$, where ${\cal K}$ is complex conjugation. The BdG Hamiltonian in the band Nambu basis becomes
\begin{equation}
\tilde H^{}_{\rm BdG}({\bf k}) = \left[ 
\begin{array}{cccc}
E^{}_u & 0 & \Delta^{}_{uu} & \Delta^{}_{ul} \\
 0 & E^{}_l & \Delta^{}_{lu} & \Delta^{}_{ll} \\
\Delta^{\ast}_{uu} & \Delta^{\ast}_{lu} & - E^{}_u & 0 \\
 \Delta^{\ast}_{ul} & \Delta^{\ast}_{ll} & 0 & - E^{}_l 
\end{array}
\right]    .
\end{equation}
Since the states at the Fermi surface of the normal state belong to the lower band, one
expects superconductivity to emerge in this band. Away from the band edge the upper band
indeed enters only through contributions suppressed by the band gap. The on-site pairing,
however, has both intra- and interband matrix elements. The intraband element is
\begin{eqnarray}
\nn
\Delta^{}_{ll}({\bf k}) &=& \Delta^{}_{SC}\langle l,{\bf k}|{\cal K}|l,-{\bf k}\rangle \\
\label{eq:formfactor}
&=& \Delta^{}_{SC}\frac{(h_1+i h_2)^2+(h_3+E_k)^2}{N_l} .
\end{eqnarray}
Near $M$, the gap structure factor acquires the simplified form
\begin{equation}
|\Delta^{}_{ll}({\bf k})|= \Delta^{}_{SC}\,\frac{ k^2}{\sqrt{k^4+\Delta_0^2}},
\end{equation}
and the phase of $\Delta^{}_{ll}({\bf k})$ winds twice around $M$. The phase itself depends on the gauge of $|l\rangle$, whereas its winding does not. 
The intraband pairing $\Delta^{}_{ll}$ thus has chiral $d+id$ symmetry.
The second intraband element is 
\begin{eqnarray}
\nn
\Delta^{}_{uu}({\bf k}) &=& \Delta^{}_{SC}\langle u,{\bf k}|{\cal K}|u,-{\bf k}\rangle \\
\label{eq:UU}
&=& \Delta^{}_{SC}\frac{(h_1+i h_2)^2+(h_3-E_k)^2}{N_u} .
\end{eqnarray}
Near $M$ its absolute value has the same low-energy approximation as $\Delta^{}_{ll}({\bf k})$ 
\begin{equation}
|\Delta^{}_{uu}({\bf k})|= \Delta^{}_{SC}\,\frac{ k^2}{\sqrt{k^4+\Delta_0^2}}.
\end{equation}
Finally, there are the interband elements 
\begin{eqnarray}
\nn
\Delta^{}_{lu}({\bf k}) & = & \Delta^{}_{SC}\langle l,{\bf k}|{\cal K}|u,-{\bf k}\rangle \\
 & = &  i\Delta^{}_{SC}\frac{h^{}_2(h^{}_1+ih^{}_2)}{E^{}_k\sqrt{h^2_1+h^2_2}}.
\end{eqnarray}
Near $M$,  
\begin{equation}
\Delta^{}_{lu}({\bf k}) \approx - \Delta^{}_{SC}.
\end{equation}
 At $M$, however,
\begin{equation}
| l \rangle = \frac{i}{\sqrt{2}} \left(
\begin{array}{c}
{\rm sgn}\,\Delta^{}_0\, \\
-i
\end{array}
\right), \; {\rm and} \;
| u \rangle = \frac{i}{\sqrt{2}} \left(
\begin{array}{c}
{\rm sgn}\,\Delta^{}_0\, \\
i
\end{array}
\right)
\end{equation}are chiral orbitals of opposite angular momentum, so
\begin{equation}
\label{eq:interband}
\langle l|{\cal K}|l\rangle = 0 , \qquad \langle l|{\cal K}|u\rangle = -1 .
\end{equation}
At the band edge, which is where the Lifshitz transition takes place, the on-site pairing is purely interband. Its effect cannot be captured by a theory projected onto the lower band, and we work with the full Hamiltonian~(\ref{eq:BdG}).

\subsection{Exact solution at the $M$ point}

At the $M$ point the asymptotic Hamiltonian reduces to 
\begin{equation}
\tilde H^{}_{\rm BdG}(M)= \left[ 
\begin{array}{cccc}
\lambda+2|\Delta^{}_0| & 0 & 0 & - \Delta^{}_{SC} \\
 0 & \lambda & - \Delta^{}_{SC} & 0 \\
0 & - \Delta^{}_{SC} & -\lambda-2|\Delta^{}_0| & 0 \\
 - \Delta^{}_{SC} & 0 & 0 & - \lambda 
\end{array}
\right]    
\end{equation}
and decouples into two  blocks, related by the particle-hole symmetry. 
The first is spanned by the particle state $|u\up\rangle$ and the hole state $|\bar l\dn\rangle$ (energies $\lambda+2|\Delta^{}_0|$ and $-\lambda$):
\begin{equation}
\label{eq:Mblock}
\left(\begin{array}{cc} \lambda+2|\Delta^{}_0|  & -\Delta^{}_{SC} \\ -\Delta^{}_{SC} & -\lambda \end{array}\right) = |\Delta^{}_0|\tau^{}_0 + k^2_\xi\tau^{}_3 -\Delta^{}_{SC}\tau^{}_1 ,
\end{equation}
cf. Eq.~(\ref{eq:LifPar}). The second, spanned by $|l\up\rangle$ and $|\bar u\dn\rangle$, is its particle-hole conjugate. With
\begin{equation}
\label{eq:rho}
\rho = \sqrt{k_\xi^4+\Delta^2_{SC}} , \ \cos2\chi=\frac{k^2_\xi}{\rho} , \ \sin2\chi=\frac{\Delta^{}_{SC}}{\rho} ,
\end{equation}
the four levels at $M$ are $\pm(|\Delta^{}_0|\pm\rho)$. The two closest to zero are
\begin{eqnarray}
\label{eq:Mstates}
|A^{}_+\rangle &=& \cos\chi\,|l\up\rangle - \sin\chi\,|\bar u\dn\rangle , \nn\\
|B^{}_-\rangle &=& \sin\chi\,|u\up\rangle + \cos\chi\,|\bar l\dn\rangle ,
\end{eqnarray}
with energies $\pm\lambda^{}_{SC}$, where
\begin{equation}
\label{eq:lamSC}
\lambda^{}_{SC} = \sqrt{k_\xi^4+\Delta^2_{SC}}-|\Delta^{}_0| .
\end{equation}
The remaining two levels, $|A^{}_-\rangle$ and $|B^{}_+\rangle$, lie at $-|\Delta^{}_0|-\rho$ and $|\Delta^{}_0|+\rho$. Since $h^{}_1=h^{}_3=0$ at $M$ also on the lattice, Eqs.~(\ref{eq:Mblock})--(\ref{eq:lamSC}) hold for the lattice model as well. For $\Delta^{}_{SC}\to0$, $\lambda^{}_{SC}\to|\lambda+|\Delta^{}_0||-|\Delta^{}_0|$, which equals $\lambda$ for $k^2_\xi>0$. For weak pairing near the Lifshitz point,
\begin{equation}
\label{eq:lamSCweak}
\lambda^{}_{SC}\simeq\lambda+\frac{\Delta^2_{SC}}{2(|\Delta^{}_0|+\lambda)} .
\end{equation}
Level repulsion between $|l\up\rangle$ and $|\bar u\dn\rangle$ pushes the relevant level up: the superconducting Lifshitz point, $\lambda^{}_{SC}=0$, lies inside the normal-state ring phase, at
\begin{equation}
\label{eq:lamc}
\lambda^{}_{c}=\sqrt{\Delta^2_0-\Delta^2_{SC}}-|\Delta^{}_0| \simeq -\frac{\Delta^2_{SC}}{2|\Delta^{}_0|} .
\end{equation}

\subsection{Closed-form spectrum}

The characteristic polynomial of the asymptotic $4\times4$ Hamiltonian~(\ref{eq:BdG}) is biquadratic. Its eigenvalues are $\pm E^{}_\pm$ with
\begin{equation}
\label{eq:spec}
E^2_\pm = \Delta^2_{SC}+\xi^2+R^2\pm2\sqrt{\Delta_0^2\Delta^2_{SC}+\xi^2R^2} ,
\end{equation}
with $\xi=k^2+k^2_\xi$ and $R^2=k^4+\Delta_0^2$. For $\Delta^{}_{SC}=0$, $E^{}_-=|\xi-R|=|E^{}_l|$, as it should. Since $E^{}_+\ge E^{}_-\ge0$, the gap can close only through the branch $E^{}_{dd}\equiv E^{}_-$, i.e., only where the product of the two branches vanishes. This product is the determinant of the Bogoliubov--de Gennes Hamiltonian,
\begin{eqnarray}
	\label{eq:det}
	&&E^2_+E^2_- = \det H^{}_{\rm BdG} = \nonumber \\
	&&\bigl(\xi^2+\Delta^2_{SC}-R^2\bigr)^2 + 4\Delta^2_{SC}k^4 ,
\end{eqnarray}
which follows from Eq.~(\ref{eq:spec}). Both terms are non-negative, and the second vanishes only at $k=0$. Hence, for $\Delta^{}_{SC}\neq0$, the Bogoliubov gap closes only at the $M$ point and only for $k_\xi^4+\Delta^2_{SC}=\Delta_0^2$, i.e., at $\lambda^{}_{SC}=0$.

\subsection{Phase diagram and Chern numbers}

\begin{figure}[t]
\includegraphics[width=\columnwidth]{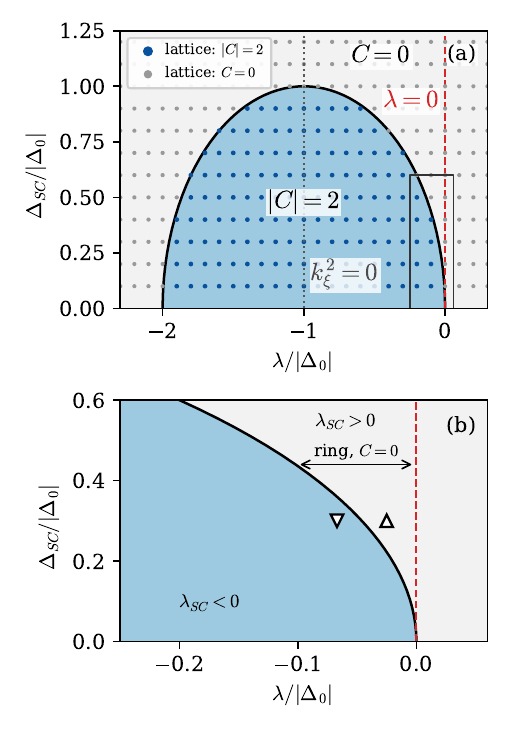}
\caption{
(a) Phase diagram of Eq.~(\ref{eq:BdG}). Shading: $\lambda^{}_{SC}<0$, i.e., $k_\xi^4+\Delta_{SC}^2<\Delta_0^2$. Dots: lattice Chern number of the two occupied BdG bands, computed on a $60\times60$ grid in momentum space~\cite{Fukui2005}, every second parameter point is shown. Dashed red: normal-state Lifshitz point $\lambda=0$; dotted: flat band at the Fermi level, $k^2_\xi=0$. (b) Zoom near the Lifshitz point. For $\lambda^{}_c<\lambda<0$ the normal state has a Fermi ring and the paired state is in the singular-metric phase. Triangles: parameters of Figs.~\ref{fig:Visual} and \ref{fig:Cond}.
}
\label{fig:Phase}
\end{figure}

Since the gap closes only on the circle 
\begin{equation}
(\lambda+|\Delta^{}_0|)^2+\Delta^2_{SC}=\Delta^2_0,
\end{equation}
and the mass inversion at $M$ involves states with winding number two (Sec.~\ref{sec:eff}), the Chern number changes by two across this circle and is constant elsewhere. 
The definition of the Chern number, its relation to the Berry flux, and its values for several benchmark models are presented in Appendix~\ref{app:Benchmarks}.
Figure~\ref{fig:Phase} shows the lattice Chern number ${\cal C}$ of the occupied BdG bands, computed with the method of Ref.~\cite{Fukui2005}, see Appendix~\ref{app:num}, on a $53\times25$ grid of $(\lambda,\Delta^{}_{SC})$. We find ${\cal C}=-2$ for $\lambda^{}_{SC}<0$ and ${\cal C}=0$ for $\lambda^{}_{SC}>0$ at all grid points except the two that lie on the boundary, where the gap vanishes.

The Chern phase has three notable features. First, its boundary on the ring side is $\lambda^{}_c<0$, Eq.~(\ref{eq:lamc}): for $\lambda^{}_c<\lambda<0$ the normal state has a Fermi ring of radius $k^2_0\simeq|\lambda|$, but the paired state is trivial. A chiral $d+id$ state requires the ring to exceed $k^2_0\simeq\Delta^2_{SC}/2|\Delta^{}_0|$. Second, the phase extends without gap closing through $k^2_\xi=0$, where the flat band lies at the Fermi level, into $k^2_\xi<0$, where the normal state is a Chern insulator with a filled ${\cal C}=-1$ band per spin. The chiral superconductor of the ring phase is therefore adiabatically connected to the paired Chern insulator; for $\Delta^{}_{SC}\to0$ the latter has ${\cal C}=2\times(-1)$. The lower boundary, $k^2_\xi=-\sqrt{\Delta_0^2-\Delta_{SC}^2}$, marks the destruction of this state by strong on-site pairing. Third, for $\Delta^{}_{SC}>|\Delta^{}_0|$ no Chern phase exists.

\section{Effective theory near the $M$ point}
\label{sec:eff}

Near the transition, the low-energy physics is that of the two levels $|A^{}_+\rangle$ and $|B^{}_-\rangle$ of Eq.~(\ref{eq:Mstates}), separated from the remote levels $|A^{}_-\rangle$ and $|B^{}_+\rangle$ by at least $2\rho$. We write 
\begin{equation}
H^{}_{\rm BdG}=H^{}_{\rm BdG}(0)+V(u,\theta^{}_k)
\end{equation}
with $u=k^2$ and $\theta^{}_k=\arctan(k^{}_2/k^{}_1)$, and project onto the low-energy doublet by L\"owdin partitioning~\cite{Lowdin1951,Winkler2003}, i.e., quasi-degenerate perturbation theory. A  Schrieffer--Wolff unitary transformation decouples the low-energy doublet 
\begin{equation}
\label{eq:InBas}
{\mathds J}=\{|A^{}_+\rangle,|B^{}_-\rangle\}
\end{equation}
from the remote levels 
\begin{equation}
\label{eq:OutBas}
{\mathds O}=\{|A^{}_-\rangle,|B^{}_+\rangle\}
\end{equation}
order by order in $V\propto u$. To second order the effective Hamiltonian is
\begin{eqnarray}
\nn
&\displaystyle
H^{\rm eff}_{ij} = E^{}_i\delta^{}_{ij}+V^{}_{ij} 
&\\
\label{eq:Lowdin}
&\displaystyle
+\frac12\sum_{r\in {\mathds O}}V^{}_{ir}V^{}_{rj}\left(\frac{1}{E^{}_i-E^{}_r}+\frac{1}{E^{}_j-E^{}_r}\right) ,
&
\end{eqnarray}
with $i,j\in {\mathds J}$, where the symmetrized denominators keep $H^{\rm eff}$ Hermitian and energy independent. The expansion parameter is $u$ divided by the distance to the remote levels, $u/2\rho$ and $u/2|\Delta^{}_0|$, so the theory is controlled for $k^2\ll\rho,|\Delta^{}_0|$. This is the momentum range of the transition and of the singular contour for small $|\lambda^{}_{SC}|$. The matrix elements are listed in Appendix~\ref{app:lowdin}. In the basis Eq.~(\ref{eq:InBas}) we obtain
\begin{equation}
\label{eq:Heff}
H^{}_{\rm eff} = \epsilon^{}_{\rm eff}(u)\tau^{}_3 + \Delta^{}_{\rm eff}(u)\left[\cos(2\theta^{}_k)\tau^{}_1 - \sin(2\theta^{}_k)\tau^{}_2\right] ,
\end{equation}
with ${\bf C}\equiv\cos2\chi=k^2_\xi/\rho$, ${\bf S}\equiv\sin2\chi=\Delta^{}_{SC}/\rho$, and
\begin{eqnarray}
\label{eq:epseff}
&&\epsilon^{}_{\rm eff}(u) = \lambda^{}_{SC} + {\bf C} u + \left(\frac{{\bf S}^2}{2\rho}-\frac{{\bf C}^2}{2|\Delta^{}_0|}\right)u^2 + O(u^3) ,\;\;\; \\
\label{eq:Deltaeff}
&&\Delta^{}_{\rm eff}(u) = {\bf  S} u - \frac{{\bf SC}(|\Delta^{}_0|+\rho)}{2|\Delta^{}_0|\rho}u^2 + O(u^3) .
\end{eqnarray}
Equation~(\ref{eq:Heff}) is a chiral $d+id$ superconductor with winding number $|W|=2$ and mass $\lambda^{}_{SC}$. The mass inversion at $\lambda^{}_{SC}=0$ changes the Chern number by $W=2$, consistent with Fig.~\ref{fig:Phase}.
Its eigenvalues are $\pm E^{}_{\rm eff}$, and the unit vector of the pseudospin texture is
\begin{equation}
	\label{eq:neff}
{\hat{\bf h}} = \frac{1}{E^{}_{\rm eff}}\bigl(\Delta^{}_{\rm eff}\cos2\theta^{}_k,\;-\Delta^{}_{\rm eff}\sin2\theta^{}_k,\;\epsilon^{}_{\rm eff}\bigr) ,
\end{equation}
with $E^{}_{\rm eff}=\sqrt{\epsilon^2_{\rm eff}+\Delta^2_{\rm eff}}$, so that its $z$ component, which enters the Berry curvature and the quantum volume below, is
\begin{equation}
	\label{eq:h3eff}
	\hat h^{}_3(u) = \frac{\epsilon^{}_{\rm eff}(u)}{\sqrt{\epsilon^2_{\rm eff}(u)+\Delta^2_{\rm eff}(u)}} ,
\end{equation}
with $\epsilon^{}_{\rm eff}$ and $\Delta^{}_{\rm eff}$ from Eqs.~(\ref{eq:epseff}) and (\ref{eq:Deltaeff}). It interpolates between $\hat h^{}_3(0)={\rm sgn}\,\lambda^{}_{SC}$ at $M$ and $\hat h^{}_3\simeq{\bf C}$ for $|\lambda^{}_{SC}|\ll u\ll\rho$.
Since ${\bf C}^2+{\bf S}^2=1$, the leading terms give 
\begin{equation}
E^2_{\rm eff}=(\lambda^{}_{SC}+{\bf C}u)^2+{\bf S}^2u^2.
\end{equation}
For $\lambda^{}_{SC}>0$ the minimum lies at $M$ and $E^{}_{\rm gap}=\lambda^{}_{SC}$. For $\lambda^{}_{SC}<0$ it lies on a ring, $u^{}_{\rm min}=|\lambda^{}_{SC}|{\bf C}$, and
\begin{equation}
\label{eq:Egap}
E^{}_{\rm gap} \simeq |\lambda^{}_{SC}|\,{\bf S} = \frac{|\lambda^{}_{SC}|\,\Delta^{}_{SC}}{\sqrt{k_\xi^4+\Delta^2_{SC}}} .
\end{equation}
For $\lambda^{}_{SC}>0$ the agreement between the approximation  Eq.~(\ref{eq:Egap}) and the minima of the full spectrum~(\ref{eq:spec}) is exact 
\begin{equation}
E^{}_{\rm gap}=\lambda^{}_{SC}.
\end{equation}
In the weak-pairing limit, ${\bf C}\to1$ and ${\bf S}\to\Delta^{}_{SC}/k^2_\xi$, and $\epsilon^{}_{\rm eff}$ reduces to the expansion of the normal-state dispersion, $\lambda+u-u^2/2|\Delta^{}_0|$. The pairing function, however, becomes 
\begin{equation}
\label{eq:EffGap}
\Delta^{}_{\rm eff}\simeq\frac{u\Delta^{}_{SC}}{|\Delta^{}_0|}\,\left(1 -\frac{u}{|\Delta^{}_0|}\right)
\end{equation}
near the transition. It differs from the projected form factor, 
\begin{equation}
\Delta^{}_{SC}\frac{u}{R}\simeq\frac{u\Delta^{}_{SC}}{|\Delta^{}_0|}\left(1-\frac{u^2}{2\Delta_0^2}\right),
\end{equation}
already at relative order $u/|\Delta^{}_0|$, i.e., at first order in $\Delta^{}_{SC}$. The correction stems from second-order processes $|l\up\rangle\to |u\up\rangle\to|\bar l\dn\rangle$ and $|l\up\rangle\to|\bar u\dn\rangle\to|\bar l\dn\rangle$, in which one step is the interband pairing and the other is the momentum-dependent band coupling. It is of the same order as the curvature terms that determine the quantum geometry of Sec.~\ref{sec:geom}.

\section{Quantum geometry of the Bogoliubov pair}
\label{sec:geom}

\subsection{Band-resolved quantum geometric tensor}

At each momentum, the two Bogoliubov bands closest to zero energy, $|\pm\rangle$ at $\pm E^{}_{dd}$, are particle-hole partners, which we call the Bogoliubov pair. Exciting the system from $|-\rangle$ to $|+\rangle$ breaks a Cooper pair at the lowest cost, $2E^{}_{dd}$, so the transitions within the Bogoliubov pair govern the low-frequency response. With the current operators $j^{}_\mu$ from Eq.~(\ref{eq:SpinCurrent}), we define the band-resolved quantum geometric tensor of this pair,
\begin{equation}
\label{eq:Q}
Q^{}_{\mu\nu} = \frac{\langle -|j^{}_\mu|+\rangle\langle +|j^{}_\nu|-\rangle}{4E^2_{dd}} \equiv g^{}_{\mu\nu} - i\Omega^{}_{\mu\nu} .
\end{equation}
For a two-band Hamiltonian ${\mathcal H}={\bf h}\cdot\boldsymbol\sigma$, 
\begin{equation}
\langle -|j^{}_\mu|+\rangle\langle +|j^{}_\nu|-\rangle={\rm Tr}\{j^{}_\mu{\cal P}^{}_+j^{}_\nu{\cal P}^{}_-\}
\end{equation}
with 
\begin{equation}
   {\cal P}^{}_\pm=\frac12\left[\sigma^{}_0\pm\frac{\mathcal H}{E}\right],
\end{equation}
and Eq.~(\ref{eq:Q}) reduces to the familiar forms~\cite{Huhtinen2022,Hill2011,Engel2023,Tong2016}, see Appendix~\ref{app:KuboEv}
\begin{eqnarray}
\label{eq:g}
g^{}_{\mu\nu} &=& \frac{1}{4} \partial^{}_{k^{}_\mu}{\bf n}\cdot\partial^{}_{k^{}_\nu}{\bf n} , \\
\label{eq:Berry}
\Omega^{}_{\mu\nu} &=& \frac{1}{4}{\bf n}\cdot\left(\partial^{}_{k^{}_\mu}{\bf n}\times\partial^{}_{k^{}_\nu}{\bf n}\right) ,
\end{eqnarray}
with ${\bf n}={\bf h}/|{\bf h}|$. 
For the four-band problem, the quantum geometric tensor $Q^{}_{\mu\nu}$ represents the outer product 
\begin{equation}
Q^{}_{\mu\nu}=a^\ast_\mu a^{}_\nu
\end{equation}
of the transition vector 
\begin{equation}
a^{}_\mu=\frac{\langle+|j^{}_\mu|-\rangle}{2E^{}_{dd}}
\end{equation}
with its conjugate.  
It therefore has rank one, and
\begin{equation}
\label{eq:identity}
\det g = \bigl[{\rm Im}(a^\ast_1a^{}_2)\bigr]^2 = \Omega^2_{12}
\end{equation}
holds exactly, for any number of bands. The Berry curvature of the pair is the circular dichroism of the pair-breaking transition, 
\begin{equation}
\Omega^{}_{12}\propto|a^{}_+|^2-|a^{}_-|^2
\end{equation}
with 
\begin{equation}
a^{}_\pm=\frac{ a^{}_1\mp ia^{}_2 }{\sqrt2}.
\end{equation}
On a contour where $\Omega^{}_{12}=0$, the transition is linearly polarized and the metric $g$ is rank deficient. 
For the isotropic asymptotic model, $g$ is diagonal in polar coordinates, and the eigenvalue that vanishes is the radial one, see Appendix~\ref{app:exactQ}.

\subsection{Singular contour}

For the effective theory~(\ref{eq:Heff}), whose pairing winds with $W=-2$ in the convention of Appendix~\ref{app:Benchmarks}, Eq.~(\ref{eq:Berry}) gives 
\begin{equation}
\Omega^{}_{12} = \frac{d}{du}\left(\frac{\epsilon^{}_{\rm eff}}{E^{}_{\rm eff}}\right).
\end{equation}
This vanishes where $\epsilon^{}_{\rm eff}/\Delta^{}_{\rm eff}$ is extremal, i.e., where
\begin{equation}
-\lambda^{}_{SC}{\bf S} - 2\lambda^{}_{SC}\beta u + (\alpha{\bf S}-\beta{\bf C})u^2=0 ,
\end{equation}
with  coefficients $\alpha$ and $\beta$ taken from  Eqs.~(\ref{eq:epseff}) and (\ref{eq:Deltaeff})
\begin{eqnarray}
\alpha&=&\frac{\mathbf S^2}{2\rho}-\frac{\mathbf C^2}{2|\Delta_0|},\\
\beta&=&-\frac{\mathbf S\mathbf C(|\Delta_0|+\rho)}{2|\Delta_0|\rho}.
\end{eqnarray}
Remarkably,
\begin{equation}
\label{eq:aSCb}
\alpha{\bf  S}-\beta{\bf C}=\frac{{\bf S}}{2\rho},
\end{equation}
 since ${\bf  S}^2+{\bf C}^2=1$, so that to leading order
\begin{equation}
\label{eq:uceff}
u^2_c\simeq2\rho\lambda^{}_{SC} ,
\end{equation}
which requires $\lambda^{}_{SC}>0$. For the $4\times4$ Hamiltonian~(\ref{eq:BdG}) with the asymptotic $H^{}_{\rm QCB}$ of Eq.~(\ref{eq:SimplHam}), the quantum geometry of the Bogoliubov pair can be obtained in closed form, see Appendix~\ref{app:exactQ}. In particular, the Berry curvature and the radial eigenvalue of the metric vanish exactly on the contour
\begin{equation}
	\label{eq:kc}
	\sqrt{k_c^4+\Delta_0^2}=\rho , \quad {\rm i.e.,} \quad k^4_c=\lambda^{}_{SC}(\lambda^{}_{SC}+2|\Delta^{}_0|) ,
\end{equation}
which to leading order agrees with Eq.~(\ref{eq:uceff}). Equation~(\ref{eq:kc}) places the contour where the normal-state band splitting $2R(k)$ equals the splitting $2\rho$ of the interband-paired levels at $M$. The contour nucleates at $M$ exactly at the topological transition and grows as $k^2_c\propto\lambda_{SC}^{1/2}$. At fixed $\lambda^{}_{SC}$ it is independent of $\Delta^{}_{SC}$. It exists only in the singular-metric phase and coexists there with the normal-state Fermi ring whenever $\lambda^{}_c<\lambda<0$. On the opposite side, i.e. in the Chern phase, 
$\Omega^{}_{12}$ has no zero for $k^2<3$ in all cases we examined.

\begin{figure*}[t]
\includegraphics[width=14cm]{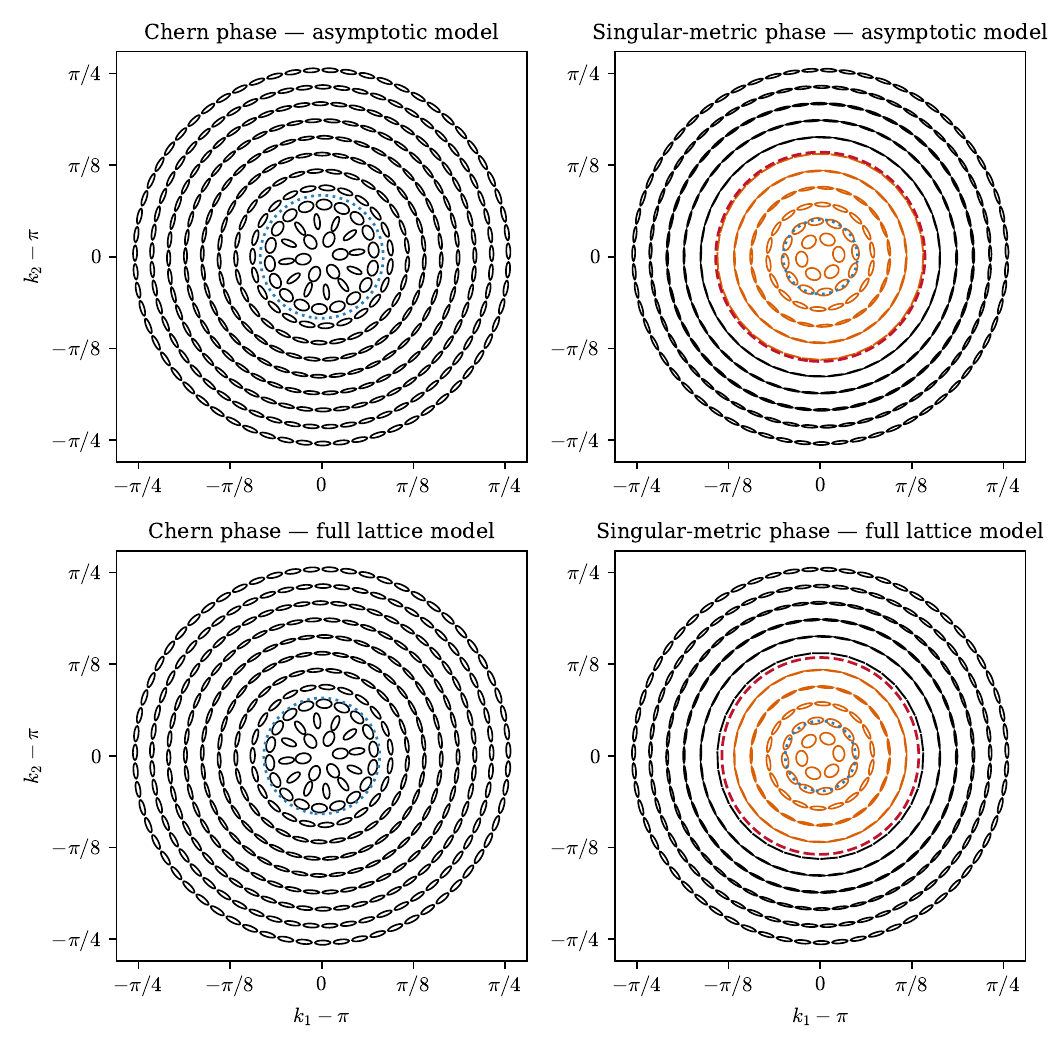}
\caption{
Metric bubbles, Eq.~(\ref{eq:BubbleEq}), of the Bogoliubov pair for $|\Delta^{}_0|=1$, $\Delta^{}_{SC}=0.3$, from the asymptotic $4\times4$ model (top) and the full lattice model (bottom), for $\lambda^{}_{SC}=-0.02$ (left, Chern phase, $\lambda=-0.067$) and $\lambda^{}_{SC}=+0.02$ (right, singular-metric phase, $\lambda=-0.025$). Shapes and orientations are exact; sizes are normalized to the ring spacing. Black (orange): $\Omega^{}_{12}>0$ ($<0$). Dashed red: contour $\det g=\Omega^{}_{12}=0$. Its radius is $k^{}_c=0.448$ from Eq.~(\ref{eq:kc}) (top) and $0.422$ on the lattice (bottom). Dotted blue: normal-state Fermi ring, present in all panels.
}
\label{fig:Visual}
\end{figure*}

Figure~\ref{fig:Visual} visualizes the geometry through metric bubbles: at every momentum, the curve
\begin{equation}
\label{eq:BubbleEq}
(g^{-1})^{\mu\nu}\delta k^{}_\mu \delta k^{}_\nu = {\rm const} ,
\end{equation}
whose semi-axes scale as the square roots of the eigenvalues of $g$ and whose area is 
\begin{equation}
\label{eq:Abub}
{\cal A}^{}_{\rm bubble}=\pi\sqrt{\det g}=\pi|\Omega^{}_{12}|.
\end{equation}
In the Chern phase the bubbles have a single handedness. In the singular-metric phase the bubbles inside the contour have the opposite handedness, as the color code shows. On approaching the contour the radial eigenvalue collapses, the bubble area shrinks to zero, and on the contour the bubbles degenerate into tangential line segments. The lattice reproduces this structure. Its contour is nearly isotropic, with $k^{}_c=0.4216$--$0.4219$ for directions between the $k^{}_1$ axis and the diagonal, 6\% smaller than in the asymptotic model.

\section{Lifshitz-controlled quantum volume}
\label{sec:volume}

\subsection{Definition}

Since $\det g=\Omega^2_{12}$, the invariant Riemannian volume element of the Bloch-state manifold of the Bogoliubov pair is
\begin{equation}
	\label{eq:RiemElt}
	dV^{}_q=\sqrt{\det g(k)}\,d^2k=|\Omega^{}_{12}(k)|\,d^2k ,
\end{equation}
and the area of the metric bubble at momentum $k$ is defined in Eq.~(\ref{eq:Abub}).
In the singular-metric phase, $\lambda^{}_{SC}>0$, the singular contour of Sec.~\ref{sec:geom} bounds a disk ${\cal D}$ of radius $k^{}_c$ around the $M$ point. Its boundary is the locus where the quantum-state manifold becomes locally one dimensional. This suggests characterizing the transition not only by the local metric, but by the quantum volume accumulated inside this dynamically selected region,
\begin{equation}
	\label{eq:B}
	\mathcal{B} = \int_{\cal D} dV^{}_q = \int_{\cal D} d^2k\,|\Omega^{}_{12}(k)| .
\end{equation}
$\mathcal B$ should not be confused with the conventional quantum volume of the Brillouin zone~\cite{Mera2021}: here the integration domain is itself selected by the singular quantum geometry and evolves with $\lambda^{}_{SC}$. By the second form of Eq.~(\ref{eq:B}), $\mathcal B$ is also the unsigned Berry flux of the Bogoliubov pair enclosed by the contour. It thus measures how much quantum-geometric weight is accumulated near the band edge, whereas the Chern number measures the global, oriented topology. Since the contour exists only for $\lambda^{}_{SC}>0$, $\mathcal B$ is defined in the singular-metric phase of the transition.

\subsection{Closed form in the effective theory}

In the effective theory~(\ref{eq:Heff}) the curvature is a total derivative, $\Omega^{}_{12}=\partial^{}_u\hat h^{}_3$ with $\hat h^{}_3$ of Eq.~(\ref{eq:h3eff}), see Appendix~\ref{app:Benchmarks} for the case of $W=-2$. Inside ${\cal D}$ it does not change sign; we checked this also for the full $4\times4$ model. With $d^2k=\pi\,du$ for isotropic integrands, Eq.~(\ref{eq:B}) becomes
\begin{equation}
	\mathcal B = \pi\int_0^{u_c}du\,\bigl|\partial^{}_u\hat h^{}_3\bigr| = \pi\bigl[\hat h^{}_3(0)-\hat h^{}_3(u^{}_c)\bigr] .
\end{equation}
At $M$, $\Delta^{}_{\rm eff}=0$ and $\epsilon^{}_{\rm eff}=\lambda^{}_{SC}>0$, so $\hat h^{}_3(0)=1$, and
\begin{equation}
	\label{eq:Bclosed}
	\mathcal B = \pi\left[1-\frac{\epsilon^{}_{\rm eff}(u^{}_c)}{\sqrt{\epsilon^2_{\rm eff}(u^{}_c)+\Delta^2_{\rm eff}(u^{}_c)}}\right] .
\end{equation}

For $\Delta^2_{\rm eff}(u^{}_c)\to0$, $\mathcal B\to0$ as well.
Since $\Delta^{}_{\rm eff}\propto\Delta^{}_{SC}$, Eq.~\eqref{eq:EffGap}, the quantum volume is generated by the pairing. At fixed $\lambda>0$, $\mathcal B=O(\Delta^2_{SC})$ for $\Delta^{}_{SC}\to0$, whereas the contour radius tends to the finite value $k^4_c=\lambda(\lambda+2|\Delta^{}_0|)$, Eq.~(\ref{eq:kc}), in a normal state without a Fermi surface. In the ring phase, $\lambda<0$, the contour exists only for $\Delta^2_{SC}>|\lambda|(2|\Delta^{}_0|-|\lambda|)$, i.e., for $\lambda>\lambda^{}_c$; on lowering $\Delta^{}_{SC}$ through this value it collapses onto $M$, not onto the normal-state Fermi ring. $\mathcal B$ is therefore defined only for $\lambda^{}_{SC}>0$, i.e., on the trivial side of the topological transition but on both sides of the normal-state Lifshitz point, and is not an order parameter of either transition.

\subsection{Approach to the transition}

For $\lambda^{}_{SC}\to0^+$ we expand Eq.~(\ref{eq:Bclosed}) around the leading-order contour, $u^2_c\simeq2\rho\lambda^{}_{SC}$, Eq.~(\ref{eq:uceff}), using ${\bf C}=k^2_\xi/\rho$ and ${\bf S}=\Delta^{}_{SC}/\rho$. We introduce $r=\epsilon^{}_{\rm eff}/\Delta^{}_{\rm eff}$, so that 
\begin{equation}
\hat h^{}_3=\frac{r}{\sqrt{1+r^2}}.
\end{equation} 
Since $\lambda^{}_{SC}\ll u^{}_c\ll1$, 
\begin{equation}
r(u^{}_c)=\frac{{\bf C}}{{\bf S}}+\delta r
\end{equation} 
with
\begin{equation}
	\begin{split}
		\delta r &= \frac{\lambda^{}_{SC}}{{\bf S}u^{}_c}+\frac{\alpha{\bf S}-\beta{\bf C}}{{\bf S}^2}\,u^{}_c \\
		&= \frac{1}{{\bf S}}\left(\frac{\lambda^{}_{SC}}{u^{}_c}+\frac{u^{}_c}{2\rho}\right) = \frac{1}{{\bf S}}\sqrt{\frac{2\lambda^{}_{SC}}{\rho}} ,
	\end{split}
\end{equation}
where we used Eq.~(\ref{eq:aSCb}). With 
$$
\frac{d\hat h^{}_3}{dr}=\frac{1}{(1+r^2)^{3/2}}={\bf S}^3
$$
at $r={\bf C}/{\bf S}$, we obtain
\begin{equation}
	\label{eq:Bcusp}
	\mathcal B \simeq \pi\left[1-{\bf C}-{\bf S}^2\sqrt{\frac{2\lambda^{}_{SC}}{\rho}}\,\right] .
\end{equation}
The quantum volume therefore approaches for $\lambda^{}_{SC}\to0^+$ its limiting value
\begin{equation}
	\label{eq:Blim}
	\mathcal B \to \pi(1-{\bf C})  = \pi\left(1-\sqrt{1-\frac{\Delta^2_{SC}}{\Delta_0^2}}\right)
\end{equation}
with a square-root cusp in $\lambda^{}_{SC}$.

\begin{table}[t]
	\caption{Quantum volume ${\cal B}$, Eq.~(\ref{eq:B}), computed numerically from the $4\times4$ asymptotic model, compared with the expansion~(\ref{eq:Bcusp}); $|\Delta^{}_0|=1$. The last row gives the limit~(\ref{eq:Blim}).}
	\label{tab:B}
	\begin{ruledtabular}
		\begin{tabular}{lcccc}
			& \multicolumn{2}{c}{$\Delta^{}_{SC}=0.3$} & \multicolumn{2}{c}{$\Delta^{}_{SC}=0.85$} \\
			$\lambda^{}_{SC}$ & $4\times4$ & Eq.~(\ref{eq:Bcusp}) & $4\times4$ & Eq.~(\ref{eq:Bcusp}) \\
			\hline
			$10^{-5}$ & 0.1434 & 0.1434 & 1.4765 & 1.4765 \\
			$10^{-4}$ & 0.1407 & 0.1407 & 1.4544 & 1.4541 \\
			$10^{-3}$ & 0.1323 & 0.1318 & 1.3835 & 1.3811 \\
			$10^{-2}$ & 0.1076 & 0.1028 & 1.1553 & 1.1316 \\
			\hline
			$0^+$ & \multicolumn{2}{c}{0.1447} & \multicolumn{2}{c}{1.4867}
		\end{tabular}
	\end{ruledtabular}
\end{table}

Table~\ref{tab:B} compares Eq.~(\ref{eq:Bcusp}) with ${\cal B}$ computed numerically from the $4\times4$ model. The agreement is better than $10^{-3}$ for $\lambda^{}_{SC}\le10^{-4}$ and better than 5\% for $\lambda^{}_{SC}=10^{-2}$, where higher orders in $u^{}_c\propto\lambda_{SC}^{1/4}$ matter.

\subsection{Interpretation}

The limiting value~(\ref{eq:Blim}) has a direct meaning: $\sin^2\chi$ is the weight of the hole state $|\bar u\dn\rangle$ in the Bogoliubov state $|A^{}_+\rangle$ at $M$, Eq.~(\ref{eq:Mstates}), at the transition. $\mathcal B$ is therefore a measure of the interband pairing at the band edge. It interpolates between $\mathcal B\simeq\pi\Delta^2_{SC}/2\Delta_0^2\to0$ for weak pairing, where the transition approaches the normal-state Lifshitz point, and $\mathcal B\to\pi$ for $\Delta^{}_{SC}\to|\Delta^{}_0|$, where the Chern phase shrinks to the point $k^2_\xi=0$ of Fig.~\ref{fig:Phase}.

It is important to emphasize that, despite a formal similarity to one, $\mathcal B$ is not an order parameter. As $\lambda^{}_{SC}\to0^+$ the area of ${\cal D}$ vanishes as, 
\begin{equation}
|{\cal D}|=\pi k^2_c\simeq\pi \sqrt{2|\Delta^{}_0|\lambda^{}_{SC}},
\end{equation}
while $\mathcal B$ stays finite, i.e. the quantum-geometric weight concentrates inside the shrinking domain. The quantity that vanishes at the transition is the size of the domain itself, $k^4_c\simeq2|\Delta^{}_0|\lambda^{}_{SC}$. The smallest metric eigenvalue and the bubble area vanish on the contour for every $\lambda^{}_{SC}>0$ and therefore do not single out the transition. This coexistence of a collapsing support and a finite integrated quantum volume is a characteristic feature of the transition. It complements the local fingerprint of Sec.~\ref{sec:geom}: the contour marks where the quantum geometry becomes singular, and $\mathcal B$ measures how much geometric weight the transition gathers inside it.

\section{Dynamical spin response}
\label{sec:EMR}

The spin conductivity follows from linear response~\cite{Kittel1963,AshcroftMermin1976,ChaikinLubensky1995,Mahan2000,BernevigHughes2013},
\begin{equation}
\sigma^{}_{\alpha\beta}(\omega) = \frac{i}{\omega + i0^{+}} \left[ K^R_{\alpha\beta}(\omega) - K^R_{\alpha\beta}(0) \right] ,
\end{equation}
with the retarded current--current correlator 
\begin{equation}
K^R_{\alpha\beta}(\omega) = -i \int^\infty_0 dt \, e^{i(\omega + i 0^{+})t} \langle [j^{}_\alpha(t),j^{}_\beta(0)] \rangle
\end{equation}
of the spin currents Eq.~(\ref{eq:SpinCurrent}) of the Bogoliubov quasiparticles~\cite{Senthil1999}. In the band basis of Eq.~(\ref{eq:BdG}), the interband part reads~\cite{Kubo1957}
\begin{eqnarray}
\nn
\sigma^{}_{\mu\nu}(\omega) &=& \frac{i\hbar}{4}\int\frac{d^2k}{(2\pi)^2} \sum_{n\neq m}\frac{f^{}_\beta(E^{}_n)-f^{}_\beta(E^{}_m)}{E^{}_{mn}} \\
\label{eq:Kubo}
&\times &\frac{M^{nm}_{\mu\nu}}{\omega-E^{}_{mn}+i0^+} .
\end{eqnarray}
The shorthands we use here are $E^{}_{mn}=E^{}_m-E^{}_n$, $M^{nm}_{\mu\nu}=\langle n|j^{}_\mu|m\rangle\langle m|j^{}_\nu|n\rangle$, 
and Fermi function $f^{}_\beta(E)=[1+e^{\beta E}]^{-1}$. For a two-band Hamiltonian the terms $(n,m)=(-,+)$ and $(+,-)$ combine into the familiar form
\begin{eqnarray}
\nn
\sigma^{}_{\mu\nu}(\omega) &=& \frac{\hbar}{4} \int\frac{d^2k}{(2\pi)^2} \frac{f^{}_\beta(E)-f^{}_\beta(-E)}{2iE} \\
\label{eq:HallMaster}
&\times &\left( \frac{{\rm Tr}\left\{j^{}_\mu{\cal P}^{}_{+}j^{}_\nu{\cal P}^{}_{-}\right\}}{\omega-2E+i0^{+}} + \frac{{\rm Tr}\left\{j^{}_\mu{\cal P}^{}_{-}j^{}_\nu{\cal P}^{}_{+}\right\}}{\omega+2E+i0^{+}} \right) , \;\;\;\;
\end{eqnarray}
in which the matrix elements are expressed through Eq.~(\ref{eq:Q}), see Appendix~\ref{app:KuboEv}. The longitudinal response probes the quantum metric, and the Hall response the Berry curvature. The explicit longitudinal and Hall contributions of the Bogoliubov pair are given in Eqs.~(\ref{eq:s11pair}) and (\ref{eq:s21pair}). In the four-band problem, the low-frequency part of Eq.~(\ref{eq:Kubo}) is dominated by the Bogoliubov pair and hence by $Q$ from Eq.~(\ref{eq:Q}). Transitions involving the remote levels set in only at $\omega\gtrsim2|\Delta^{}_0|$ but contribute to the static Hall response. In the static limit at $T=0$, Eq.~(\ref{eq:Kubo}) reduces to the TKNN form~\cite{TKNN1982},
\begin{equation}
\label{eq:quant}
\frac{\pi\,{\rm Re}\,\sigma^{}_{21}(0)}{\sigma^{}_u} = - {\cal C} , \qquad \sigma^{}_u=\frac{\hbar}{8} ,
\end{equation}
with ${\cal C}$ the Chern number of the occupied BdG bands. The static spin Hall response is therefore quantized: it equals $2$ in the Chern and $0$ in the singular-metric phase.

\subsection{Drude contribution}

The intraband contribution follows from the limit $E^{}_m\to E^{}_n$ in Eq.~(\ref{eq:Kubo}), in which the difference quotient of Fermi functions becomes $-\partial f(E^{}_n)/\partial E^{}_n$. By the Hellmann--Feynman theorem, 
\begin{equation}
\langle n|j^{}_\mu|n\rangle=\partial^{}_{k^{}_\mu}E^{}_n,
\end{equation} 
so the Drude weight
\begin{equation}
D^{}_{\mu\nu} = -\hbar\sum_n\int\frac{d^2k}{(2\pi)^2}\frac{\partial f(E^{}_n)}{\partial E^{}_n}\,\partial^{}_{k^{}_\mu}E^{}_n\,\partial^{}_{k^{}_\nu}E^{}_n,
\end{equation}
see Appendix~\ref{app:KuboEv}, is governed solely by the dispersion. The real part is 
\begin{equation}
\sigma^D_{\mu\nu}=\frac{\pi}{2}D^{}_{\mu\nu}\delta(\omega)
\end{equation}
in the clean limit. For $\lambda^{}_{SC}\neq0$ the spectrum is fully gapped and $D^{}_{\mu\nu}=0$ at $T=0$. At $\lambda^{}_{SC}=0$ the gap closes only at $M$, where the quasiparticle velocity also vanishes, so the Drude weight remains zero. It becomes finite at $T>0$.

\subsection{Interband spin conductivities}

\begin{figure*}[t]
\includegraphics[width=16cm]{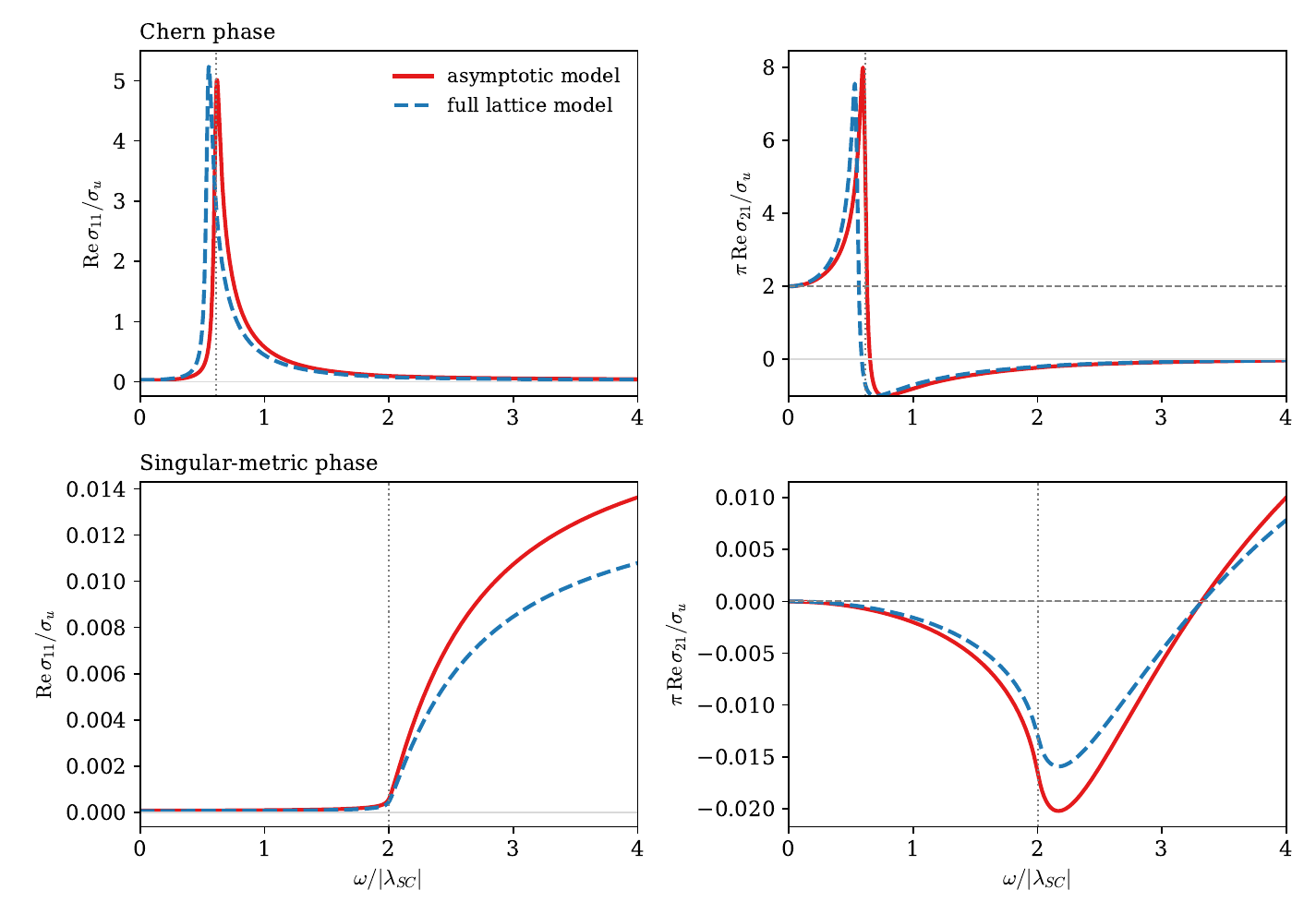}
\caption{
Spin conductivities of Eq.~(\ref{eq:BdG}) in units of $\sigma^{}_u=\hbar/8$, with the Hall part plotted as $\pi{\rm Re}\,\sigma^{}_{21}/\sigma^{}_u$, for $|\Delta^{}_0|=1$, $\Delta^{}_{SC}=0.3$, $\eta=0.02|\lambda^{}_{SC}|$, and $T=0$. Solid red: asymptotic model; dashed blue: full lattice model. Top row, $\lambda^{}_{SC}=-0.02$ ($\lambda=-0.067$, Chern phase): resonance at $2E^{}_{\rm gap}$ (gray dotted, Eq.~(\ref{eq:Egap})) and static Hall value $-{\cal C}=2$ (gray dashed). Bottom row, $\lambda^{}_{SC}=+0.02$ ($\lambda=-0.025$, singular-metric phase, with a normal-state Fermi ring): threshold at $2\lambda^{}_{SC}$ (gray dotted) and static Hall value $0$.
}
\label{fig:Cond}
\end{figure*}

Figure~\ref{fig:Cond} shows Eq.~(\ref{eq:Kubo}) evaluated for the asymptotic and for the full lattice model at $T=0$, see Appendix~\ref{app:num}. The static Hall values are $1.999$ (asymptotic) and $1.998$ (lattice) in the Chern phase and $0.000$ in both models in the singular-metric phase, as required by Eq.~(\ref{eq:quant}).

In the Chern phase ($\lambda^{}_{SC}=-0.02$), ${\rm Re}\,\sigma^{}_{11}$ has a pronounced resonance at $\omega^{}_{\rm res}=2E^{}_{\rm gap}$, at $0.615|\lambda^{}_{SC}|$ in the asymptotic model, in agreement with Eq.~(\ref{eq:Egap}), which gives $0.612|\lambda^{}_{SC}|$. It lies well below the scale $2|\lambda^{}_{SC}|$. At the same frequency the Hall conductivity rises from its plateau, peaks, changes sign, and decays toward zero. In the lattice model the resonance lies at $0.550|\lambda^{}_{SC}|$. This shift comes entirely from the momentum dependence of the Haldane term, $h^{}_2\simeq\Delta^{}_0(1-k^2/8)$ near $M$, which the asymptotic Hamiltonian~(\ref{eq:SimplHam}) neglects. With this correction, the asymptotic model gives $2E^{}_{\rm gap}=0.5417|\lambda^{}_{SC}|$, the lattice value. In the effective theory, the correction adds $|\Delta^{}_0|u/8$ to $\epsilon^{}_{\rm eff}$ (in units of $t/2$). Apart from this shift, the line shapes agree closely.

In the singular-metric phase ($\lambda^{}_{SC}=+0.02$) there is no resonance. ${\rm Re}\,\sigma^{}_{11}$ sets in at the threshold $2\lambda^{}_{SC}$, and $\sigma^{}_{21}$, which starts from zero, shows only a weak cusp there. The normal state at these parameters has a Fermi ring (Fig.~\ref{fig:Visual}, dotted). The response follows the superconducting Lifshitz mass $\lambda^{}_{SC}$, not the normal-state one. Dynamical spin spectroscopy thus distinguishes the two phases through the quantized static Hall plateau and through the presence or absence of the sub-gap resonance.

\section{Relation to the band-projected theory}
\label{sec:proj}

Since the normal-state Fermi surface lies in the lower band, a natural shortcut is to keep only the intraband pairing~(\ref{eq:formfactor}) and work with the $2\times2$ Hamiltonian in the basis $(|l,\up,{\bf k}\rangle,{\cal K}|l,\dn,-{\bf k}\rangle)$, which projects the BdG-Hamiltonian onto the lowest energy level only. In a gauge in which the phase of $\Delta^{}_{ll}$ equals $2\theta^{}_k$,
\begin{equation}
\label{eq:proj2}
H^{}_{\rm proj} = \epsilon(u)\tau^{}_3 + \Delta^{}_d(u)\left[\cos(2\theta^{}_k)\tau^{}_1 - \sin(2\theta^{}_k)\tau^{}_2\right] ,
\end{equation}
with $\epsilon=u+k^2_\xi-R$ and $\Delta^{}_d=u\Delta^{}_{SC}/R$. Its curvature~(\ref{eq:Berry}) is a total derivative, see Appendix~\ref{app:Benchmarks}, and its Berry flux 
\begin{equation}
\nu=\frac{1}{\pi}\int d^2k\,\Omega^{}_{12}
\end{equation}
is
\begin{equation}
\label{eq:nuproj}
\nu^{}_{\rm proj} = -{\rm sgn}\,\lambda + \frac{k^2_\xi}{\sqrt{k_\xi^4+\Delta^2_{SC}}} ,
\end{equation}
which jumps by two at $\lambda=0$ but takes non-integer values, e.g., $1.755$ and $-0.232$ for $|\Delta^{}_0|=1$, $\Delta^{}_{SC}=0.85$, $\lambda=\mp0.02$. 
Because of the finite UV contribution, it is erroneous to think of Eq.~(\ref{eq:nuproj}) as a Chern number.
Note that $k_\xi^2=|\Delta_0|+\lambda$. The singular contours of this model, 
\begin{equation}
\partial^{}_u\left(\frac{\epsilon}{\Delta^{}_d}\right)=0,
\end{equation}
lie on the ring side at 
\begin{equation}
u^2_c\simeq2|\lambda||\Delta^{}_0|
\end{equation}
for $\lambda<0$. Comparison with Secs.~\ref{sec:SC}--\ref{sec:EMR} shows three deficiencies:

(i)~{\it Transition point.} Equation~(\ref{eq:proj2}) misses the interband pairing~(\ref{eq:interband}), which is the only pairing channel at $M$. It therefore places the transition at $\lambda=0$ instead of $\lambda^{}_{SC}=0$. For $\Delta^{}_{SC}=0.85$ the true transition is at $\lambda^{}_c=-0.473$, and both values $\lambda=\mp0.02$ lie in the singular-metric phase, with full gaps of $0.30$ and $0.33$ instead of the projected $0.013$ and $0.02$.

(ii)~{\it Quantization.} The Nambu basis of Eq.~(\ref{eq:proj2}) depends on ${\bf k}$. The Berry curvature of the $2\times2$ model then depends on the phase convention for $|l\rangle$: for $\lambda=-0.02$ it gives $|\nu|=1.755$ in the $2\theta^{}_k$ gauge and $2.00$ in the gauge of Sec.~\ref{sec:SC}. The physical currents $\partial^{}_{\bf k}H^{}_{\rm BdG}$ contain the band Berry connection $A^{}_l$ in addition. If the pairing were purely intraband, the correct interband curvature of the pair would follow from the gauge-covariant phase gradient $\nabla\phi-2A^{}_l$. We find numerically that it equals $(|\Delta^{}_0|/R)\,\Omega^{}_{12}$ with $\Omega^{}_{12}$ computed from Eq.~(\ref{eq:proj2}), and that the total Chern number is the integer $|{\cal C}|=2$ or $0$. The non-integer plateaus of Eq.~(\ref{eq:nuproj}) are an artifact of the projection.

(iii)~{\it Geometry.} Even for $\Delta^{}_{SC}\to0$, where the transition points coincide, the singular contour lies on the opposite side of the transition. The reason is the $u^2$ term of the pairing function (Sec.~\ref{sec:eff}). In the projected theory the relevant combination is 
\begin{equation}
\alpha {\bf S} - \beta{\bf C}=-\frac{{\bf S}}{2|\Delta^{}_0|}.
\end{equation}
With the interband corrections it becomes $+{\bf S}/2\rho$ as in Eq.~(\ref{eq:aSCb}), which moves the contour from $\lambda<0$ to $\lambda^{}_{SC}>0$. Near the Fermi ring both descriptions agree, since there the intraband pairing dominates. Away from it, intraband and interband contributions to the current vertex are of the same order, $\Delta^{}_{SC}k/|\Delta^{}_0|$. A band-projected theory is therefore adequate for the spectrum close to the Fermi surface, but not for the topology or the quantum geometry of the transition.

\section{Discussion and conclusions}
\label{sec:concl}

We have shown that a single control parameter---the superconducting Lifshitz mass $\lambda^{}_{SC}$ \eqref{eq:lamSC} ---organizes the spectrum, topology, quantum geometry, and dynamical spin response of on-site singlet pairing in the Haldane-gapped checkerboard lattice Chern band. These properties do not evolve independently; on the contrary, they are different manifestations of the same reconstruction at the band edge near the $M$ point. Although the analytical treatment uses the asymptotic Hamiltonian near the $M$ point, the lattice calculations reproduce the phase diagram, the singular contour, and the spin-response signatures, with only modest quantitative shifts: the contour radius is 6\% smaller, and the resonance is shifted by the momentum dependence of the Haldane term.

The paired state is a chiral $d+id$ superconductor with $|{\cal C}|=2$, but its topological transition is not the normal-state Lifshitz transition. At the band edge, the two band states are chiral orbitals of opposite angular momenta, and the on-site pairing acts purely between them. The exact solution at $M$ point identifies $\lambda^{}_{SC}$, which reduces to the normal-state Lifshitz mass $\lambda$ without pairing, and the closed-form spectrum shows that the gap closes nowhere else. The Chern phase therefore fills the half-disk $k_\xi^4+\Delta^2_{SC}<\Delta_0^2$. It is separated from the normal-state Lifshitz point by a window in which a Fermi ring coexists with a trivial superconductor in the singular-metric phase; it continues without gap closing into the paired Chern insulator of the filled band, and it disappears for $\Delta^{}_{SC}>|\Delta^{}_0|$. Because the spectrum is gapped on both sides, the Chern number, and with it the static spin Hall response, is quantized for any pairing amplitude.

The most direct geometric fingerprint of the transition is the singular contour of the Bogoliubov pair. It nucleates at $k=0$, i.e., at the $M$ point, exactly at $\lambda^{}_{SC}=0$, obeys the closed form $$\sqrt{k_c^4+\Delta_0^2}=\sqrt{k_\xi^4+\Delta_{SC}^2},$$ and exists only on the trivial side. On this contour one principal eigenvalue of the quantum metric vanishes. The metric bubbles collapse into tangential line segments, radial displacements cease to produce a finite quantum distance, and locally the Bloch-state manifold loses one effective dimension. Because the band-resolved quantum geometric tensor has rank one, the exact local identity $\sqrt{\det g}=|\Omega^{}_{12}|$ holds beyond the two-band setting. It makes the relation transparent: the vanishing of one metric eigenvalue and the zero of the Berry curvature occur on the same manifold, where the pair-breaking transition is linearly polarized. The geometric and Berry-curvature reconstructions are therefore two descriptions of the same critical electronic structure.

The quantum volume $\mathcal B$ \eqref{eq:B} provides a complementary, nonlocal measure of this reconstruction. Its domain ${\cal D}$, enclosed by the singular contour, is itself selected by the transition, which distinguishes $\mathcal B$ from the conventional quantum volume of the full Brillouin zone. Although the area of ${\cal D}$ collapses as $\lambda^{}_{SC}\to0^+$, $\mathcal B$ tends to the finite value $2\pi\sin^2\chi$, the weight of the interband-paired component in the Bogoliubov state at $M$. The scale that vanishes at criticality is the size of the domain itself, $k^4_c\simeq2|\Delta^{}_0|\lambda^{}_{SC}$. This coexistence of a collapsing support and a finite integrated quantum volume is a characteristic feature of the transition.

The dynamical spin response provides the experimentally accessible counterpart. The static spin Hall conductivity switches between the quantized plateaus $2$ and $0$ at $\lambda^{}_{SC}=0$. In the Chern phase the Bogoliubov minimum moves to a finite momentum, and the resulting low-energy scale produces a pronounced resonance at $2E^{}_{\rm gap}\simeq2|\lambda^{}_{SC}|\Delta^{}_{SC}/\rho$, accompanied by a dispersive anomaly of the transverse response. The singular-metric phase shows only a threshold at $2\lambda^{}_{SC}$, even when the normal state has a Fermi ring. Dynamical spin spectroscopy therefore tracks the superconducting, not the normal-state, Lifshitz mass.

Taken together, these results suggest viewing the superconducting Lifshitz transition as more than a rearrangement of quasiparticle energies. It acts as an organizing principle for the paired state: the collapse of a spectral scale, the change of the Chern number by two, the emergence of a rank-deficient quantum metric, the concentration of quantum-geometric volume, and the anomalous dynamical spin response all follow from the same control parameter. In this sense, the transition realizes a geometric critical phenomenon in which spectral reconstruction, Berry-curvature topology, quantum geometry, and dynamical response are inseparable aspects of a single transition.\\


\subsection{Outlook}

As we pointed out in the companion Letter~\cite{PRL}, it is interesting to consider realizing the system proposed in this paper with ultracold atoms or ultracold ions that offer unprecedented possibilities of control and design \cite{LSA17}. The book covers indeed most of the theoretical ideas developed until 2017 and beyond. It does not cover the recent amazing progress in the field of quantum simulators (QS), in particular concerning subjects related to the present paper: quantum simulators of Lattice Gauge Theories \cite{BBC20, ABB21}, 
There are, however, more directions developing rapidly: Studies of practical quantum advantage of  QS \cite{DBK22}, simulating non-Markovian dynamics in open quantum systems; there is also amazing progress in the design of quantum simulators for quantum open systems \cite{XVS26}, analysis of practical quantum advantage of quantum simulators  \cite{DBK22}, or quantum simulation via synthetic dimension approach with cold atoms \cite{RLY26}. Finally, there is amazing progress in experiments with dipolar gases \cite{CFF23}.

 The basic Hamiltonian $H_{\rm QCB}$ is easily realized in a square lattice with two-component fermions, two-component bosons, or Bose-Fermi mixtures. Such systems naturally include on-site interaction (leading to $\Delta_{\rm SC}$ coupling. For the design of similar quantum simulators leading to exotic forms of superconductivity, see, for instance, references: \cite{MSL10}, where the $p$-wave superconductivity was studied in the square lattice with a Fermi-Bose mixture, \cite{DL10}, where other exotic forms of superconductivity were considered in a Fermi-Bose mixture with dipolar interactions. Here we demonstrated the possibility of generating $p$-, $d$-, and even higher-order superconductors, employing effects of dipole interactions. In \cite{JGD13}, we discussed engineering of $p$--wave interactions in ultracold atoms using nanoplasmonic traps.
 
Even more interesting forms of control of both tunneling and interactions are offered by quantum simulators of non-standard Hubbard models, cf. \cite{DEH11,DGH15}; in all these cases the use of natural, or laser-induced dipole-dipole interactions may be essential (for a review see \cite{Bar08,LMS09}).

\begin{acknowledgments}
The Opole group acknowledges support from the Julian Schwinger Foundation for Physics Research under Grant No. JSF-22-10-0001A. 
M.L. acknowledges support from: MCIN/AEI (PGC2018-0910.13039/501100011033,  CEX2019-000910-S/10.13039/501100011033, Plan National STAMEENA PID2022-139099NB, I00, project funded by MCIN/AEI/10.13039/501100011033 and by the “European Union NextGenerationEU/PRTR" (PRTR-C17.I1), FPI); Fundació Cellex; Fundació Mir-Puig; 
Generalitat de Catalunya (European Social Fund FEDER and CERCA program;
Barcelona Supercomputing Center MareNostrum (FI-2023-3-0024); 
EU funding  (EU Horizon 2020 FET-OPEN QU-ATTO, 101168628, HORIZON-CL4-2022-QUANTUM-02-SGA  PASQuanS2.1.  

\end{acknowledgments}

\appendix

\section{Benchmark models for topological quantization}
\label{app:Benchmarks}

As background for Secs.~\ref{sec:geom} and \ref{sec:proj} we evaluate the Berry flux
\begin{equation}
\label{eq:nuApp}
\nu=\frac{1}{\pi}\int_{\mathds R^2}d^2k\,\Omega^{}_{12} , \ \Omega^{}_{12}=\frac14\,{\bf n}\cdot(\partial^{}_1{\bf n}\times\partial^{}_2{\bf n}) ,
\end{equation}
of four standard continuum two-band models $H={\bf h}({\bf k})\cdot\boldsymbol\sigma$, with ${\bf n}={\bf h}/|{\bf h}|$, $|{\bf h}| = \sqrt{h^2_1+h^2_2+h^2_3}$, and $\partial^{}_\mu\equiv\partial^{}_{k^{}_\mu}$. Since the components of $\partial^{}_\mu{\bf n}$ parallel to ${\bf n}$ drop out of the triple product,
\begin{equation}
\label{eq:triple}
{\bf n}\cdot(\partial^{}_1{\bf n}\times\partial^{}_2{\bf n}) = \frac{{\bf h}\cdot(\partial^{}_1{\bf h}\times\partial^{}_2{\bf h})}{|{\bf h}|^3} ,
\end{equation}
which is the form we evaluate below. All four models, as well as the band-projected Hamiltonian~(\ref{eq:proj2}) and the effective Hamiltonian~(\ref{eq:Heff}), are isotropic, with in-plane components that wind $W$ times around the origin,
\begin{equation}
{\bf n} = (\sin\Theta\cos(W\theta),\, \sin\Theta\sin(W\theta),\, \cos\Theta), 
\end{equation}
$\Theta=\Theta(k) $. Then $\partial_k{\bf n}\times\partial_\theta{\bf n} = W\sin\Theta\,\Theta'(k)\,{\bf n}$, and with $\partial_1{\bf n}\times\partial_2{\bf n}=k^{-1}\,\partial_k{\bf n}\times\partial_\theta{\bf n}$,
\begin{equation}
\label{eq:OmW}
\Omega^{}_{12} = -\frac{W}{4k}\,\frac{d\hat h^{}_3}{dk} = -\frac{W}{2}\,\frac{d\hat h^{}_3}{du} ,
\end{equation}
with $\hat h^{}_3=h^{}_3/|{\bf h}|=\cos\Theta$ and $u=k^2$.
The Berry-curvature integral is therefore a total derivative, and with $d^2k=\pi\,du$ for isotropic integrands the Berry flux reduces to its boundary values,
\begin{equation}
\label{eq:Boundary}
\nu=\frac{W}{2}\Bigl[\hat h_3(k=0)-\hat h_3(k\to\infty)\Bigr] .
\end{equation}
For $W=\mp2$ this gives $\Omega_{12}=\pm\partial_u\hat h_3$, as used in Secs.~\ref{sec:geom} and \ref{sec:proj}. The infrared term is always $\pm1$, and the value of $\nu$ is decided by the ultraviolet term. Three cases arise.
(i) $\hat h_3(\infty)=\pm1$: the pseudospin tends to a single pole, the momentum plane compactifies to a sphere, and $\nu={\cal C}$ is a genuine Chern number. This requires the diagonal part of $\mathbf h$ to outgrow the off-diagonal one, as for the $p+ip$ superconductor.
(ii) $\hat h_3(\infty)=0$: $\nu=\tfrac W2\hat h_3(0)$ is integer (half-integer for $W=1$), but the pseudospin approaches the equator with winding $W$ rather than a single point, so $\nu$ is a Berry flux, not a topological invariant. This covers the massive Dirac model and the gapped quadratic band touching.
(iii) Otherwise $\nu$ is not quantized, as for the continuum $d+id$ model.
In all three cases the change of $\nu$ at a gap closing is local and equals the change of the lattice Chern number. The four models below realize all three cases; Table~\ref{tab:bench} summarizes the results. In each case we evaluate the integral directly and check it against Eq.~(\ref{eq:Boundary}).

\begin{table}[b]
\caption{Berry flux, Eq.~(\ref{eq:Boundary}), of the benchmark continuum models; $\epsilon^{}_k=k^2/2m-\mu$ and $\gamma=\sqrt{1+(2m\Delta_{sc})^2}$.}
\label{tab:bench}
\begin{ruledtabular}
\begin{tabular}{lccccc}
Model & $W$ & $\hat h_3(0)$ & $\hat h_3(\infty)$ & $\nu$ & case \\
\hline
massive Dirac & 1 & ${\rm sgn}\,m$ & 0 & $\tfrac12{\rm sgn}\,m$ & (ii) \\
$p+ip$ & 1 & $-{\rm sgn}\,\mu$ & 1 & $-\tfrac12(1+{\rm sgn}\,\mu)$ & (i) \\
gapped QBT & 2 & ${\rm sgn}\,m$ & 0 & ${\rm sgn}\,m$ & (ii) \\
continuum $d+id$ & 2 & $-{\rm sgn}\,\mu$ & $\gamma^{-1}$ & $-{\rm sgn}\,\mu-\gamma^{-1}$ & (iii)
\end{tabular}
\end{ruledtabular}
\end{table}

\subsection{Massive Dirac fermion}

For $H^{}_D = k^{}_1\sigma^{}_1 + k^{}_2\sigma^{}_2 + m \sigma^{}_3$ we have $\partial^{}_1{\bf h}=(1,0,0)$, $\partial^{}_2{\bf h}=(0,1,0)$, hence ${\bf h}\cdot(\partial^{}_1{\bf h}\times\partial^{}_2{\bf h})=m$ and $|{\bf h}|^2=k^2+m^2$. With Eqs.~(\ref{eq:nuApp}) and (\ref{eq:triple}),
\begin{equation}
\begin{split}
\nu &= \frac{1}{4\pi}\int d^2k\,\frac{m}{(k^2+m^2)^{3/2}} \\
&= \frac{m}{4}\int_0^\infty\frac{du}{(u+m^2)^{3/2}} = \frac{1}{2}\,{\rm sgn}\,m .
\end{split}
\end{equation}
This is the half-quantized flux of a single Dirac cone [case (ii)], in agreement with Eq.~(\ref{eq:Boundary}) for $W=1$, $\hat h_3(0)={\rm sgn}\,m$, and $\hat h_3(\infty)=0$.

\subsection{Chiral $p+ip$ superconductor}

For 
$$H = \Delta^{}_{0}(k^{}_1\sigma^{}_1 + k^{}_2\sigma^{}_2) + \epsilon^{}_k \sigma^{}_3$$ 
with $\epsilon^{}_k = k^2/2m - \mu,$
\begin{equation}
\partial^{}_{1}{\bf h} = \Bigl(\Delta^{}_{0},0,\frac{k^{}_1}{m}\Bigr) , \qquad
\partial^{}_{2}{\bf h} = \Bigl(0,\Delta^{}_{0},\frac{k^{}_2}{m}\Bigr) ,
\end{equation}
and
\begin{equation}
{\bf h}\cdot(\partial^{}_{1}{\bf h}\times\partial^{}_{2}{\bf h}) = \Delta^{2}_{0}\Bigl(\epsilon^{}_k-\frac{k^2}{m}\Bigr) = -\Delta^{2}_{0}(\epsilon^{}_k + 2\mu) .
\end{equation}
We change variables to $\epsilon=\epsilon^{}_k$, using $d^2k=\pi\,du=2\pi m\,d\epsilon$ with $\epsilon\in(-\mu,\infty)$ and $|{\bf h}|^2=\epsilon^2+a(\epsilon+\mu)$, $a=2m\Delta_0^2$:
\begin{equation}
\nu = -\frac{m\Delta^{2}_{0}}{2} \int^\infty_{-\mu} d\epsilon\, \frac{\epsilon + 2\mu}{\left[\epsilon^2 + a(\epsilon + \mu)\right]^{3/2}} .
\end{equation}
The integrand is a total derivative,
\begin{eqnarray}
\frac{a}{2}(\epsilon+2\mu)\left[\epsilon^2+a(\epsilon+\mu)\right]^{-3/2}=\nonumber \\
\frac{d}{d\epsilon}\left\{\epsilon\left[\epsilon^2+a(\epsilon+\mu)\right]^{-1/2}\right\}
\end{eqnarray}
so that
\begin{equation}
\nu = -\frac{1}{2}\left.\frac{\epsilon}{\sqrt{\epsilon^2 + a(\epsilon+\mu)}}\right|^{\infty}_{-\mu} = -\frac{1}{2}\bigl(1+{\rm sgn}\,\mu\bigr) .
\end{equation}
Hence $\nu=-1$ for $\mu>0$ and $\nu=0$ for $\mu<0$, with the value at $\mu=0$ undefined. Since $\hat h_3(\infty)=1$, the momentum plane compactifies to a sphere, and $\nu$ is a genuine Chern number, $\nu=\mathcal{C}$ [case (i)].

\subsection{Gapped quadratic band touching}

For $H^{}_{\rm QBT} = (k^2_1-k^2_2)\sigma^{}_1 + 2 k^{}_1k^{}_2\sigma^{}_2 + m \sigma^{}_3$,
\begin{equation}
\partial^{}_{1}{\bf h} = 2(k^{}_1, k^{}_2,0), \qquad
\partial^{}_{2}{\bf h} = 2(-k^{}_2, k^{}_1,0),
\end{equation}
so ${\bf h}\cdot(\partial^{}_{1}{\bf h}\times\partial^{}_{2}{\bf h}) = 4m k^2$ and $|{\bf h}|^2=k^4+m^2$. Then
\begin{equation}
\begin{split}
\nu &= \frac{1}{4\pi}\int d^2k\,\frac{4mk^2}{(k^4+m^2)^{3/2}} \\
&= \int_0^\infty du\,\frac{mu}{(u^2+m^2)^{3/2}} = {\rm sgn}\,m ,
\end{split}
\end{equation}
since 
\begin{equation}
\frac{d}{du}\frac{1}{(u^2+m^2)^{1/2}}=-\frac{u}{(u^2+m^2)^{3/2}}.
\end{equation}
The in-plane components wind twice and $\hat h_3(\infty)=0$: $\nu$ is an integer Berry flux, but not a topological invariant [case (ii)].

\subsection{Continuum $d+id$ superconductor}

This model~\cite{Read2000,Tsvelik1994} is closest to the effective Hamiltonians~(\ref{eq:Heff}) and (\ref{eq:proj2}),
\begin{equation}
H^{}_{d+id} = \Delta^{}_{sc}(k^2_1-k^2_2)\sigma^{}_1 + 2\Delta^{}_{sc} k^{}_1k^{}_2\sigma^{}_2 + \epsilon^{}_k \sigma^{}_3 .
\end{equation}
Now
\begin{eqnarray}
\nn
\partial^{}_{1}{\bf h} &=& \Bigl(2\Delta^{}_{sc}k^{}_1,\,2\Delta^{}_{sc}k^{}_2,\,\frac{k^{}_1}{m}\Bigr) , \\
\partial^{}_{2}{\bf h} &=& \Bigl(-2\Delta^{}_{sc}k^{}_2,\,2\Delta^{}_{sc}k^{}_1,\,\frac{k^{}_2}{m}\Bigr) ,
\end{eqnarray}
and, using $(k^2_1-k^2_2)^2+4k^2_1k^2_2=k^4$,
\begin{equation}
{\bf h}\cdot(\partial^{}_{1}{\bf h}\times\partial^{}_{2}{\bf h}) = 4\Delta^{2}_{sc}k^2\Bigl(\epsilon^{}_k-\frac{k^2}{2m}\Bigr) = -4\mu\Delta^{2}_{sc}k^2 .
\end{equation}
With $|{\bf h}|^2=\Delta^2_{sc}u^2+\epsilon^2$ and $\epsilon=u/2m-\mu$,
\begin{equation}
\nu = -\int_0^\infty du\,\frac{\mu\Delta^2_{sc}u}{(\Delta^2_{sc}u^2+\epsilon^2)^{3/2}} .
\end{equation}
Since $u\,d\epsilon/du-\epsilon=\mu$, the integrand is again a total derivative,
\begin{eqnarray}
\frac{d}{du}\frac{\epsilon}{\sqrt{\Delta^2_{sc}u^2+\epsilon^2}} &=& \frac{\Delta^2_{sc}u\,(u\,\epsilon'-\epsilon)}{(\Delta^2_{sc}u^2+\epsilon^2)^{3/2}} \nonumber \\ &=&\frac{\mu\Delta^2_{sc}u}{(\Delta^2_{sc}u^2+\epsilon^2)^{3/2}} ,
\end{eqnarray}
and
\begin{eqnarray}
\nu &=& -\left.\frac{\epsilon}{\sqrt{\Delta^2_{sc}u^2+\epsilon^2}}\right|_0^\infty \nonumber \\
&=&- {\rm sgn}\,\mu - \frac{1}{\sqrt{1 + (2m\Delta^{}_{sc})^2}} .
\end{eqnarray}
Since $\hat h_3(\infty)=1/\sqrt{1+(2m\Delta_{sc})^2}$ is in general neither $0$ nor $\pm1$, $\nu$ is not quantized [case (iii)], and calling it a Chern number is incorrect. In the weak-pairing limit $\Delta_{sc}\to0^+$ the pairing becomes subdominant at large momenta, $\hat h_3(\infty)\to1$, and $\nu\to-\operatorname{sgn}\mu-1$ recovers the Chern number of the weak-pairing $d+id$ state~\cite{Read2000}, $|{\cal C}|=2$ for $\mu>0$. This limit does not commute with setting $\Delta_{sc}=0$, where $\Omega_{12}\equiv0$: for $\mu>0$ the Berry curvature collapses onto the Fermi surface as $\Delta_{sc}\to0$, while its integral stays finite. In the opposite limit $\Delta_{sc}\to\infty$, $\hat h_3(\infty)\to0$ and $\nu\to-\operatorname{sgn}\mu$ becomes a Berry flux of type (ii).
\section{Computation of matrix elements in the Kubo formula}
\label{app:KuboEv}

\subsection{Two-band projector algebra}

For a two-band Hamiltonian ${\mathcal H}={\bf h}\cdot\boldsymbol\sigma$ with $E=|{\bf h}|$, the projectors are ${\cal P}^{}_\pm=(E\sigma^{}_0\pm{\bf h}\cdot\boldsymbol\sigma)/2E$ and $j^{}_\mu=\partial^{}_\mu h^{}_\alpha\,\sigma^{}_\alpha$. All traces below follow from $(\alpha,\beta,\gamma\neq 0)$
\begin{eqnarray}
\nn
&&{\rm Tr}\{\sigma^{}_\alpha\sigma^{}_\beta\}=2\delta^{}_{\alpha\beta} , \qquad {\rm Tr}\{\sigma^{}_\alpha\sigma^{}_\beta\sigma^{}_\gamma\}=2i\epsilon^{}_{\alpha\beta\gamma} , \\
&&{\rm Tr}\{\sigma^{}_\alpha\sigma^{}_\gamma\sigma^{}_\beta\sigma^{}_\delta\}=2(\delta^{}_{\alpha\gamma}\delta^{}_{\beta\delta}-\delta^{}_{\alpha\beta}\delta^{}_{\gamma\delta}+\delta^{}_{\alpha\delta}\delta^{}_{\beta\gamma}) .
\end{eqnarray}

{\it Intraband matrix elements.}---These enter the Drude contribution of Sec.~\ref{sec:EMR}:
\begin{eqnarray}
\nn
&\displaystyle
{\rm Tr}\left\{j^{}_\mu{\cal P}^{}_{\pm}j^{}_\nu{\cal P}^{}_{\pm}\right\} = \frac{\partial^{}_\mu h^{}_\alpha \partial^{}_\nu h^{}_\beta}{4E^2}
&\\
\nn
&\displaystyle
 \times{\rm Tr}\left\{\sigma^{}_\alpha (E\sigma^{}_0 \pm {\bf h}\cdot\boldsymbol\sigma)\sigma^{}_\beta(E\sigma^{}_0 \pm {\bf h}\cdot\boldsymbol\sigma) \right\} 
&\\
\nn
&\displaystyle
= \frac{\partial^{}_\mu h^{}_\alpha \partial^{}_\nu h^{}_\beta}{2E^2} \Bigl\{ E^2\delta^{}_{\alpha\beta} \pm iE h^{}_\gamma\underbrace{(\epsilon^{}_{\alpha\beta\gamma} + \epsilon^{}_{\alpha\gamma\beta})}_{=0} &\\
\nn
&\displaystyle
+ h^{}_\gamma h^{}_\delta (\delta^{}_{\alpha\gamma}\delta^{}_{\beta\delta} - \delta^{}_{\alpha\beta}\delta^{}_{\gamma\delta} + \delta^{}_{\alpha\delta}\delta^{}_{\beta\gamma}) \Bigr\} 
&\\
\nn
&\displaystyle
= \frac{({\bf h}\cdot\partial^{}_\mu{\bf h})({\bf h}\cdot\partial^{}_\nu{\bf h})}{E^2} + \underbrace{\frac{E^2-{\bf h}^2}{2E^2}\,\partial^{}_\mu{\bf h}\cdot\partial^{}_\nu{\bf h}}_{=0} 
&\\
\label{eq:DrudeTr}
&\displaystyle 
= \left(\partial^{}_\mu E \right)\left(\partial^{}_\nu E \right) ,
&
\end{eqnarray}
where in the last step we used $E\,\partial^{}_\mu E=\frac12\partial^{}_\mu({\bf h}\cdot{\bf h})={\bf h}\cdot\partial^{}_\mu{\bf h}$. For any number of bands the same result follows from the Hellmann--Feynman theorem, $\langle n|j^{}_\mu|n\rangle=\partial^{}_\mu E^{}_n$, which is the form used in Sec.~\ref{sec:EMR}.

{\it Interband matrix elements.}---With the opposite sign in the second projector, the term linear in ${\bf h}$ no longer cancels, and
\begin{eqnarray}
\nn
&\displaystyle
{\rm Tr}\left\{j^{}_\mu{\cal P}^{}_{+}j^{}_\nu{\cal P}^{}_{-}\right\} = \frac{\partial^{}_\mu h^{}_\alpha \partial^{}_\nu h^{}_\beta}{4E^2} 
& \\
&\displaystyle
\times{\rm Tr}\left\{\sigma^{}_\alpha (E + {\bf h}\cdot\boldsymbol\sigma)\sigma^{}_\beta(E - {\bf h}\cdot\boldsymbol\sigma) \right\} &\\
\nn
&\displaystyle
= \partial^{}_\mu h^{}_\alpha \partial^{}_\nu h^{}_\beta \left[\delta^{}_{\alpha\beta} - \frac{h^{}_\alpha h^{}_\beta}{E^2} - \frac{i}{E}\,\epsilon^{}_{\alpha\beta\gamma}h^{}_\gamma\right] 
&\\
\nn
&\displaystyle
= \partial^{}_\mu{\bf h}\cdot\partial^{}_\nu{\bf h} - \frac{({\bf h}\cdot\partial^{}_\mu{\bf h})({\bf h}\cdot\partial^{}_\nu{\bf h})}{E^2} &\\
&\displaystyle - \frac{i}{E}\,{\bf h}\cdot(\partial^{}_\mu{\bf h}\times\partial^{}_\nu{\bf h}) .&
\end{eqnarray}
With ${\bf n}={\bf h}/E$ one has $\partial^{}_\mu{\bf n}\cdot\partial^{}_\nu{\bf n}=[\partial^{}_\mu{\bf h}\cdot\partial^{}_\nu{\bf h}-({\bf h}\cdot\partial^{}_\mu{\bf h})({\bf h}\cdot\partial^{}_\nu{\bf h})/E^2]/E^2$ and Eq.~(\ref{eq:triple}). Therefore
\begin{equation}
\label{eq:MatrTr}
\frac{1}{4E^2}{\rm Tr}\left\{j^{}_\mu{\cal P}^{}_{\pm}j^{}_\nu{\cal P}^{}_{\mp}\right\} = g^{}_{\mu\nu} \mp i\Omega^{}_{\mu\nu} ,
\end{equation}
with $g$ and $\Omega$ of Eqs.~(\ref{eq:g}) and (\ref{eq:Berry}); the lower sign follows from ${\bf h}\to-{\bf h}$ in the projectors. This is the two-band form of Eq.~(\ref{eq:Q}), since 
\begin{equation}
{\rm Tr}\{j^{}_\mu{\cal P}^{}_+j^{}_\nu{\cal P}^{}_-\}=\langle-|j^{}_\mu|+\rangle\langle+|j^{}_\nu|-\rangle.
\end{equation}

\subsection{Reduction of the Kubo formula}

In Eq.~(\ref{eq:Kubo}) the pairs $(n,m)=(-,+)$ and $(+,-)$ of a two-band Hamiltonian give
\begin{equation}
\frac{i\hbar}{4}\,\frac{f^{}_\beta(-E)-f^{}_\beta(E)}{2E} 
\left[\frac{M^{-+}_{\mu\nu}}{\omega-2E+i0^+}+\frac{M^{+-}_{\mu\nu}}{\omega+2E+i0^+}\right] ,
\end{equation}
with 
\begin{equation}
M^{-+}_{\mu\nu}={\rm Tr}\{j^{}_\mu{\cal P}^{}_+j^{}_\nu{\cal P}^{}_-\}
\end{equation}
and 
\begin{equation}
M^{+-}_{\mu\nu}={\rm Tr}\{j^{}_\mu{\cal P}^{}_-j^{}_\nu{\cal P}^{}_+\}.
\end{equation}
This is Eq.~(\ref{eq:HallMaster}). In the four-band problem, the same two terms give the contribution of the Bogoliubov pair, with $M^{-+}_{\mu\nu}=4E^2_{dd}Q^{}_{\mu\nu}$ and $M^{+-}_{\mu\nu}=4E^2_{dd}Q^\ast_{\mu\nu}$ from Eq.~(\ref{eq:Q}). At $T=0$, $f^{}_\beta(-E^{}_{dd})-f^{}_\beta(E^{}_{dd})=1$, and the pair contribution is
\begin{equation}
\begin{split}
\sigma^{\rm pair}_{\mu\nu}(\omega) &= \frac{i\hbar}{2}\int\frac{d^2k}{(2\pi)^2}\,E^{}_{dd} \\
&\times\left[\frac{Q^{}_{\mu\nu}}{\omega-2E^{}_{dd}+i0^+}+\frac{Q^\ast_{\mu\nu}}{\omega+2E^{}_{dd}+i0^+}\right] .
\end{split}
\end{equation}
For an isotropic model, $Q$ transforms as a tensor under rotations of ${\bf k}$, so the angular average of $g^{}_{12}$ vanishes. With $Q^{}_{11}=g^{}_{11}$ and $Q^{}_{21}=g^{}_{12}+i\Omega^{}_{12}$, the longitudinal and transverse parts become
\begin{eqnarray}
\label{eq:s11pair}
\sigma^{\rm pair}_{11}(\omega) &=& \frac{i\hbar}{2} \int\frac{d^2k}{(2\pi)^2} \, g^{}_{11} E^{}_{dd} \left( \frac{1}{D^{}_-} + \frac{1}{D^{}_+}\right), \\
\label{eq:s21pair}
\sigma^{\rm pair}_{21}(\omega) &=& -\frac{\hbar}{2} \int\frac{d^2k}{(2\pi)^2} \, \Omega^{}_{12} E^{}_{dd} \left(\frac{1}{D^{}_-} - \frac{1}{D^{}_+}\right) , \;\;\;
\end{eqnarray}
with $D^{}_\pm=\omega\pm2E^{}_{dd}+i0^+$.
The longitudinal response at $\omega\simeq2E^{}_{dd}$ thus measures the quantum metric of the pair, and the Hall response its Berry curvature. In the static limit, Eq.~(\ref{eq:s21pair}) gives $\pi\,{\rm Re}\,\sigma^{\rm pair}_{21}(0)/\sigma^{}_u=\pi^{-1}\int d^2k\,\Omega^{}_{12}$, the Berry flux of the pair, Eq.~(\ref{eq:nuApp}). The quantized total, Eq.~(\ref{eq:quant}), also contains the transitions involving the remote levels.

\section{L\"owdin partitioning near the $M$ point}
\label{app:lowdin}

We order the basis at $k=0$ as $({\mathds J},{\mathds O})=(\{|A^{}_+\rangle,|B^{}_-\rangle\};\{|A^{}_-\rangle,|B^{}_+\rangle\})$, cf. Eqs.(\ref{eq:InBas}) and (\ref{eq:OutBas}), with $|A^{}_+\rangle$ and $|B^{}_-\rangle$ from Eq.~(\ref{eq:Mstates}), 
\begin{equation}
|A^{}_-\rangle=\sin\chi|l\up\rangle+\cos\chi|\bar u\dn\rangle,
\end{equation}
and 
\begin{equation}
|B^{}_+\rangle=\cos\chi|u\up\rangle-\sin\chi|\bar l\dn\rangle.
\end{equation}
The unperturbed energies are $\lambda^{}_{SC}$, $-\lambda^{}_{SC}$, $-|\Delta^{}_0|-\rho$, and $|\Delta^{}_0|+\rho$. The momentum-dependent part of the asymptotic Hamiltonian is
\begin{equation}
V = u\,\tau^{}_3\otimes\bigl[\sigma^{}_0+\cos(2\theta^{}_k)\sigma^{}_3+\sin(2\theta^{}_k)\sigma^{}_1\bigr] .
\end{equation}
Using 
\begin{equation}
\langle l|[\cos(2\theta^{}_k)\sigma^{}_3+\sin(2\theta^{}_k)\sigma^{}_1]|u\rangle=e^{2i\theta^{}_k},
\end{equation}
we find the nonzero matrix elements
\begin{eqnarray}
\nn
&&V^{}_{A_+A_+}=-V^{}_{B_-B_-}=u\;{\bf C} , \qquad V^{}_{A_+B_-}=u\;{\bf S}\,e^{2i\theta^{}_k} , \\
\nn
&&V^{}_{A_+A_-}=V^{}_{B_-B_+}=u\;{\bf S} , \qquad V^{}_{A_+B_+}=u\;{\bf C}\,e^{2i\theta^{}_k} , \\
&&V^{}_{B_-A_-}=-u\;{\bf C}\,e^{-2i\theta^{}_k} ,
\end{eqnarray}
with ${\bf C}=\cos2\chi$ and ${\bf S}=\sin2\chi$. The second-order L\"owdin correction,
\begin{equation}
H^{(2)}_{ij}=\frac12\sum_{r\in {\mathds O}}V^{}_{ir}V^{}_{rj}\left(\frac{1}{E^{}_i-E^{}_r}+\frac{1}{E^{}_j-E^{}_r}\right) ,
\end{equation}
evaluated to leading order in $u$, gives
\begin{eqnarray}
\nn
H^{(2)}_{A_+A_+} &=& -H^{(2)}_{B_-B_-} = \left(\frac{{\bf S}^2}{2\rho}-\frac{{\bf C}^2}{2|\Delta^{}_0|}\right)u^2 , \\
H^{(2)}_{A_+B_-} &=& -\frac{{\bf SC}(|\Delta^{}_0|+\rho)}{2|\Delta^{}_0|\rho}\,u^2\,e^{2i\theta^{}_k} ,
\end{eqnarray}
where we used $E^{}_{A_+}-E^{}_{A_-}=E^{}_{B_+}-E^{}_{B_-}=2\rho$ and $E^{}_{A_+}-E^{}_{B_+}=E^{}_{A_-}-E^{}_{B_-}=-2|\Delta^{}_0|$. Together with the first-order terms this yields Eqs.~(\ref{eq:Heff})--(\ref{eq:Deltaeff}). 

\section{Exact quantum geometry of the Bogoliubov pair}
\label{app:exactQ}

With $\tau^{}_i$ acting in Nambu and $\sigma^{}_i$ in sublattice space, the asymptotic Hamiltonian~(\ref{eq:BdG}) reads 
\begin{equation}
H=\tau^{}_3\otimes(\xi\sigma^{}_0+u\,m^{}_\theta)+\Delta^{}_0\tau^{}_0\otimes\sigma^{}_2+\Delta^{}_{SC}\tau^{}_1\otimes\sigma^{}_0,
\end{equation}
with $u=k^2$ and $m^{}_\theta=\cos2\theta^{}_k\,\sigma^{}_3+\sin2\theta^{}_k\,\sigma^{}_1$. Since $m^{}_\theta=U^{}_\theta\sigma^{}_3U^\dagger_\theta$ with $U^{}_\theta=e^{-i\theta^{}_k\sigma^{}_2}$, which commutes with $\sigma^{}_2$ and the $\tau^{}_i$,
\begin{equation}
H({\bf k}) = U^{}_\theta H^{}_0(u)U^\dagger_\theta , 
\end{equation}
where 
\begin{equation}
H^{}_0(u) = \tau^{}_3\otimes(\xi\sigma^{}_0+u\sigma^{}_3)+\Delta^{}_0\tau^{}_0\otimes\sigma^{}_2+\Delta^{}_{SC}\tau^{}_1\otimes\sigma^{}_0 .
\end{equation}
Hence the relation between the states of respective Hamiltonians is also via the same unitary transformation
\begin{equation}
|\pm\rangle=U^{}_\theta|\pm^{}_0\rangle;\;\; {\rm and}\;\; \partial^{}_\theta H=-i[\sigma^{}_2,H],
\end{equation}
so that
\begin{equation}
	\langle+|\partial^{}_\theta H|-\rangle=2iE^{}_{dd}M^{}_\theta , \ \langle-|\partial^{}_uH|+\rangle=M^{}_u ,
\end{equation}
with 
\begin{equation}
M^{}_\theta=\langle+^{}_0|\sigma^{}_2|-^{}_0\rangle,\;\; M^{}_u=\langle-^{}_0|\partial^{}_uH^{}_0|+^{}_0\rangle,
\end{equation}
and 
\begin{equation}
\partial^{}_uH^{}_0=\tau^{}_3\otimes(1+\sigma^{}_3).
\end{equation}
The product $M^{}_uM^{}_\theta$ is independent of the phases of $|\pm^{}_0\rangle$, and it is real because $H^{}_0$ is invariant under the antiunitary operation $\sigma^{}_3{\cal K}$ ($\cal K$ is  complex conjugation). With $j^{}_k=2k\,\partial^{}_uH$ and $\Omega^{}_{12}=k^{-1}\Omega^{}_{k\theta}$, the tensor~(\ref{eq:Q}) is diagonal in polar coordinates,
\begin{equation}
	g^{}_{\rm rad}=\frac{uM_u^2}{E^2_{dd}} , \ g^{}_{\rm tan}=\frac{M_\theta^2}{u} , \  \Omega^{}_{12}=-\frac{M^{}_uM^{}_\theta}{E^{}_{dd}} ,
\end{equation}
which makes $\det g=\Omega^2_{12}$ explicit. To evaluate the matrix elements we use
\begin{eqnarray}
	H_0^2&=&\xi^2+R^2+\Delta^2_{SC}+X , \nonumber \\ X&=&2u\xi\,\sigma^{}_3+2\Delta^{}_0\sigma^{}_2(\xi\tau^{}_3+\Delta^{}_{SC}\tau^{}_1),\nonumber \\
	X^2&=&4\Gamma^2, \ \Gamma=(\Delta_0^2\Delta^2_{SC}+\xi^2R^2)^{1/2}.
\end{eqnarray}
The Bogoliubov pair spans the eigenspace $X=-2\Gamma$, with projector $\Pi=\frac12(\tau^{}_0\otimes\sigma^{}_0-X/2\Gamma)$, which reproduces $E^2_{dd}=E^2_-$ of Eq.~(\ref{eq:spec}). Introducing 
$$
{\cal P}^{}_\pm=\frac12\Pi\left(\tau^{}_0\otimes\sigma^{}_0\pm \frac{H^{}_0}{E^{}_{dd}}\right),
$$
we obtain
\begin{eqnarray}
M^{}_uM^{}_\theta &=& {\rm Tr}\{{\cal P}^{}_-\partial^{}_uH^{}_0{\cal P}^{}_+\sigma^{}_2\}, \\ 
M_\theta^2 &=& {\rm Tr}\{{\cal P}^{}_+\sigma^{}_2{\cal P}^{}_-\sigma^{}_2\}.
\end{eqnarray}
Evaluating the traces with $X^2=4\Gamma^2$ gives explicitly
\begin{eqnarray}
	M^{}_uM^{}_\theta&=&\frac{\Delta^2_{SC}|\Delta^{}_0|\,u\,(\Gamma-w)}{E^2_{dd}\Gamma^2} , \nonumber \\  M_\theta^2&=&\frac{\Delta^2_{SC}\Delta_0^2u^2}{E^2_{dd}\Gamma^2} ,
\end{eqnarray}
with $w=\Delta_0^2+u\xi$. Finally, 
\begin{equation}
\Gamma^2-w^2=\Delta_0^2(\rho^2-R^2),
\end{equation}
so that
\begin{eqnarray}
	\nn
	\Omega^{}_{12} &=& -\frac{\Delta^2_{SC}|\Delta^{}_0|^3\,u\,(\rho^2-R^2)}{E^3_{dd}\Gamma^2(\Gamma+w)} , \\
    g^{}_{\rm tan} &=& \frac{\Delta^2_{SC}\Delta_0^2\,u}{E^2_{dd}\Gamma^2} , \\
	g^{}_{\rm rad} &=& \frac{\Delta^2_{SC}\Delta_0^4\,u\,(\rho^2-R^2)^2}{E^4_{dd}\Gamma^2(\Gamma+w)^2} .
\end{eqnarray}
The denominator $\Gamma+w$ could vanish only where $\Gamma^2=w^2$ with $w<0$, i.e., at $R=\rho$; there, however, $w=\rho^2+u^{}_ck^2_\xi>0$ because $\rho^2>u^{}_c|k^2_\xi|$. Hence $\Gamma+w>0$ for all $k$. For $u>0$ the tangential eigenvalue is positive, while $\Omega^{}_{12}$ and $g^{}_{\rm rad}$ vanish if and only if $R(k)=\rho$, which is Eq.~(\ref{eq:kc}). 

\section{Numerical methods}
\label{app:num}

{\it Chern numbers.} For the lattice Chern number we use the periodic (cell) gauge of the Bloch Hamiltonian, in which $H^{}_{\rm BdG}({\bf k}+{\bf G})=H^{}_{\rm BdG}({\bf k})$. We evaluate the non-Abelian link variables of the two occupied BdG bands on a $60\times60$ grid~\cite{Fukui2005}. The normal-state lower band gives ${\cal C}=-1$.

{\it Quantum geometry.} The tensor~(\ref{eq:Q}) is computed from the eigenvectors of the $4\times4$ Hamiltonian, with current operators obtained by central differences, $\delta k=10^{-6}$. For the lattice we use the sublattice-position convention of Eq.~(\ref{eq:HQBC}), which yields the physical current operators.

{\it Kubo formula.}---Because the asymptotic model is isotropic, we evaluate the rotation-invariant combinations $(\sigma^{}_{11}+\sigma^{}_{22})/2$ and $(\sigma^{}_{21}-\sigma^{}_{12})/2$ along a single direction, using $\int d^2k=\pi\int du$ with $u\in[0,3\times10^3]$ on a non-uniform grid of $8\times10^5$ points. For the lattice we combine a polar grid in the disk $|{\bf k}-(\pi,\pi)|<0.9$, with $1.7\times10^4$ radial and $96$ angular points, with a uniform $700\times700$ grid elsewhere. Transition energies are binned with resolution $2\times10^{-5}$ below $0.5$, and $0^+$ is replaced by $\eta=0.02|\lambda^{}_{SC}|$. Applied to the $2\times2$ model~(\ref{eq:proj2}), the same code reproduces Eq.~(\ref{eq:nuproj}) to four digits. Applied to the $4\times4$ model, it gives the static values quoted in Sec.~\ref{sec:EMR}.


%

\end{document}